\documentclass[sigconf]{aamas}

\usepackage{amsfonts}
\usepackage{amsmath}
\usepackage{amsthm}
\usepackage{array}
\usepackage{balance}
\usepackage{bm}
\usepackage{booktabs}   
\usepackage{enumitem}
\usepackage[T1]{fontenc}
\usepackage{graphicx}
\graphicspath{{figs/}}
\usepackage[utf8]{inputenc}
\usepackage{latexsym}
\usepackage{makecell}
\usepackage{microtype}
\usepackage{multirow}
\usepackage{nicefrac}
\usepackage{tabularx}
\usepackage{url}
\usepackage{wrapfig}
\usepackage{xcolor}
\newcolumntype{C}[1]{>{\centering\arraybackslash}m{#1}}
\renewcommand{\tabularxcolumn}[1]{m{#1}}

\submissionType{Research Paper Track}

\title[]{Characterizing LLM Artificial Societies\\ with the Standard Cross-Cultural Sample}

\author{Ryuji Hashimoto}
\affiliation{
  \institution{The University of Tokyo}
  \city{Tokyo}
  \country{Japan}}
\email{hashimoto-ryuji419@g.ecc.u-tokyo.ac.jp}

\author{Kai Otsubo}
\affiliation{
  \institution{The University of Tokyo}
  \city{Tokyo}
  \country{Japan}}
\email{k.otsubo686@gmail.com}

\author{Giuseppe M. Ferro}
\affiliation{
  \institution{Princeton University}
  \city{New Jersey}
  \country{United States}}
\email{giuseppe.ferro@princeton.edu}

\author{Kiyoshi Izumi}
\affiliation{
  \institution{The University of Tokyo}
  \city{Tokyo}
  \country{Japan}}
\email{izumi@sys.t.u-tokyo.ac.jp}

\begin{abstract}

LLM-based social simulations can generate multifaceted societies whose characteristics extend beyond prespecified phenomena. Existing evaluations typically focus on whether particular phenomena are reproduced, providing limited means to characterize how outcomes across multiple social domains combine into a societal configuration. We introduce a society-level evaluation framework based on the Standard Cross-Cultural Sample (SCCS), which maps simulation outputs into an externally defined, multidimensional representation. Using an LLM annotator, the framework constructs SCCS profiles of artificial societies, enabling systematic characterization of multidomain societal configurations and analysis of their dependence on simulation design choices. We apply the framework to 80 artificial societies generated under eight conditions in an LLM-based hunter-gatherer simulation. The resulting profiles show diverse social configurations, including characteristics not directly specified by the simulation settings and profiles that are atypical relative to the empirical SCCS reference set. Matched-pair analyses further identify systematic differences associated with simulation design choices and show that their effects vary across combinations of design factors. These results illustrate how a shared society-level representation can support the characterization of artificial societies and systematic analysis of how their characteristics vary with simulation design choices.
\end{abstract}


\newcommand{\BibTeX}{\rm B\kern-.05em{\sc i\kern-.025em b}\kern-.08em\TeX}

\begin{document}




\maketitle 


\section{Introduction}
Large language models (LLMs) are enabling a new class of social simulations. Their ability to make context-dependent decisions allows social simulations to represent rich forms of human interaction. Recent studies have used LLM agents to simulate diverse social processes such as formation of social relationships~\citep{generative_agents}, urban dynamics~\citep{citysim}, social media dynamics~\citep{mosaic}, and economic behavior~\citep{econagent}. Emerging LLM-based simulations unify those within a single environment~\citep{econsimulacra}, resulting in multifaceted artificial societies.

The validity of LLM-based social simulations is commonly assessed by examining whether specific phenomena observed in real societies are reproduced in simulation. Depending on the research question, studies have evaluated correspondence at different levels, including individual behavior~\citep{validation_behavior1}, population-level response distributions~\citep{validation_distribution1, xie2026evaluating}, and collective social dynamics~\citep{validation_collective_dynamics1}. Such evaluations typically begin with a phenomenon of interest and assess its correspondence with empirical observations using measures tailored to that phenomenon. This phenomenon-level validation provides empirical grounds for determining whether an artificial society reproduces the particular aspect of social reality under investigation.

However, phenomenon-level validation is not designed to characterize the artificial society that forms around the prespecified phenomena. Even when a simulation matches particular empirical phenomena, it therefore remains unclear what broader social configuration has developed or how that configuration depends on the simulation design. This limitation is especially consequential for LLM-based social simulation. Unlike conventional agents whose behavior is largely constrained by predefined rules, LLM agents make context-dependent decisions across multiple social domains through a single decision model. Their interactions can therefore jointly shape outcomes in domains beyond those explicitly targeted for validation. In other words, evaluating each target phenomenon in isolation does not reveal how these outcomes combine into a broader societal configuration. Yet, there is currently no standardized framework for representing such multidimensional artificial societies in a common descriptive space and systematically examining how simulation design choices shape their characteristics.

To address this gap, we introduce a society-level evaluation framework based on the Standard Cross-Cultural Sample (SCCS)~\citep{sccs}. The framework maps simulation trajectories into an externally defined, multidimensional representation that is distinct from the simulation's generative mechanisms and prespecified evaluation targets. This places artificial societies in a common descriptive space with empirically coded societies, enabling us to examine the social configurations they develop and how simulation design choices shape their multidimensional characteristics.

\begin{figure*}[t]
    \centering
    \includegraphics[width=\linewidth]{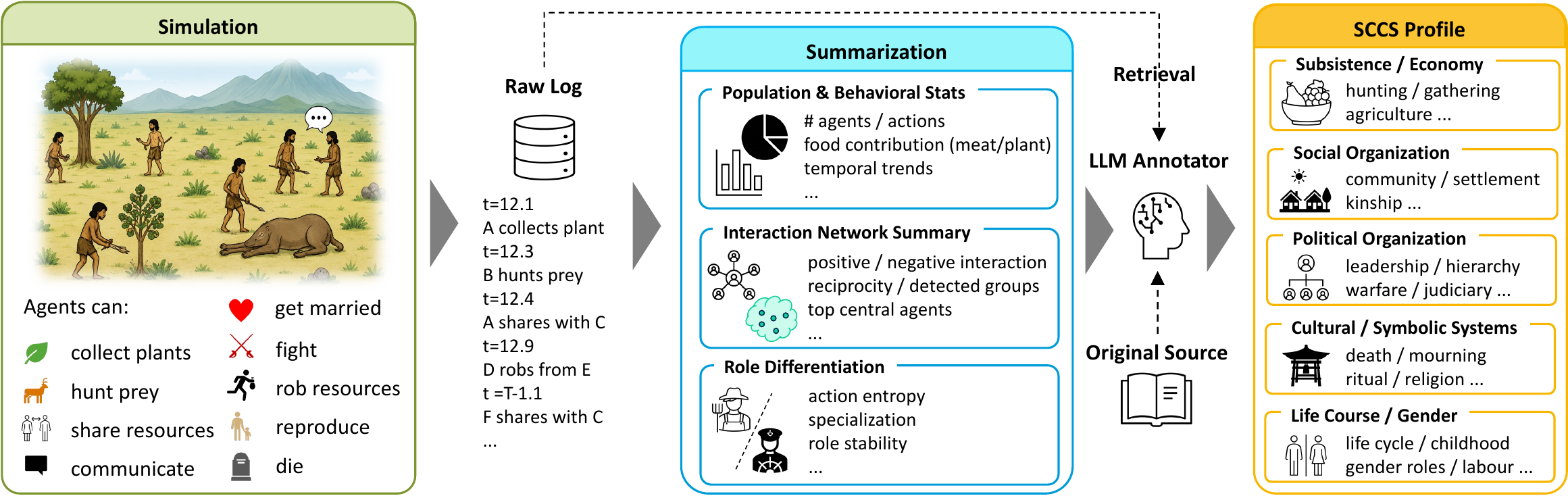}
    \caption{
        Overview of the SCCS-based society-level evaluation pipeline. Simulation events are recorded in raw logs and summarized into multiple levels of descriptive statistics. For each SCCS variable, the LLM annotator retrieves relevant evidence from the underlying raw logs and applies variable-specific coding instructions derived from the original SCCS sources. By combining the structured summaries, retrieved log evidence, and source-grounded coding instructions, the annotator assigns SCCS codes and constructs a standardized, multidomain profile of the simulated society.
    }
    \label{Fig:sccs_evaluation_pipeline}
\end{figure*}

To demonstrate our framework, we use an LLM-based hunter-gatherer society simulation adapted from \citet{why_are_we_moral} as a testbed for multidomain social interactions. Agents interact through subsistence, resource sharing, conflict, and social communication, allowing us to examine the broader societal configurations emerging from their interactions. We examine two complementary aspects: what kinds of societies develop and which simulation design choices shape their characteristics. Accordingly, we address the following research questions:
\begin{itemize}[leftmargin=*, nosep]
\item \textbf{RQ1 (Society Characterization)}: What kinds of artificial societies are generated? We use SCCS profiles to examine whether simulations that are similar in particular phenomena nevertheless differ in their broader societal configurations.
\item \textbf{RQ2 (Design Attribution)}: Which simulation design choices are associated with which societal characteristics? We examine how the LLM backend, resource conditions, and agent personas affect multiple societal dimensions, and whether these effects depend on the other design choices.
\end{itemize}
For RQ1, we find differentiated social configurations, many of which are atypical relative to the empirical SCCS reference set. Even societies that are similar in a focal phenomenon can differ substantially across other domains, revealing broader configurations that phenomenon-specific evaluation would miss. For RQ2, we find that design choices affect multiple societal dimensions: the LLM backend produces the largest overall shift, while resource effects extend beyond wealth to sharing, conflict, and communication. These effects also vary across combinations of design choices, showing that societal outcomes depend on the joint simulation configuration.

\section{Related Work}
\subsection{Validation of LLM-based Social Simulation}
Existing validation of LLM-based social simulations can be broadly categorized into four approaches according to the level of empirical comparison. First, individual-level validation examines whether LLM agents reproduce human decisions in experiments, economic games, or real-world behavioral traces~\citep{validation_behavior1,validation_behavior2,validation_behavior3,validation_behavior4,validation_behavior5}. Second, population-level validation compares simulated populations with empirical distributions~\citep{validation_distribution1,validation_distribution2,econagent}. Third, interaction-level validation tests whether interactions among LLM agents reproduce known patterns of macro-level dynamics~\citep{validation_collective_dynamics1,validation_collective_dynamics2,validation_collective_dynamics3,validation_structure1,validation_structure2,validation_structure3,citysim}. Finally, intervention-based validation examines whether simulated societies respond to external shocks consistently with empirical findings~\citep{validation_intervention}. While these approaches empirically ground prespecified phenomena, they neither capture broader societal characteristics nor provide a common representation for comparing artificial and real-world societies. Society-level characterization complements such phenomenon-level validation by addressing these limitations.

\subsection{Comparing Societies Using the SCCS}
The SCCS~\citep{sccs} is an ethnographic dataset comprising 186 societies, each coded using a standardized set of variables spanning diverse aspects of social organization and culture. This standardized representation enables societies to be characterized along common dimensions. The SCCS has been widely used for cross-cultural comparison, both to examine associations among societal characteristics~\citep{sccs_example_1} and, more recently, to investigate the emergence of cultural traits while accounting for shared historical relationships among societies~\citep{sccs_example_2,sccs_example_3,sccs_example_4}. These properties make the SCCS particularly suitable for our purpose: it provides an established, multidimensional representation for characterizing societies along a common set of social and cultural dimensions.

\section{Proposed Method}

We propose a society-level evaluation framework that represents simulated societies in the SCCS space, enabling their systematic characterization and comparison with real societies. The key idea is to treat the SCCS as a shared representation between simulated and real societies. Figure~\ref{Fig:sccs_evaluation_pipeline} provides an overview of the framework.

\subsection{Society-Level Evaluation Framework}
Let $\mathcal{S}$ denote a social simulation and $\tau_{\mathcal{S}}$ its generated trajectory. Rather than evaluating prespecified phenomena, we characterize the resulting society using a common set of societal dimensions provided by the SCCS. Given selected SCCS variables $\mathcal{V}=\{v_1,\ldots,v_K\}$, we define the society's profile as $\mathbf{z}_{\mathcal{S}}=(z_{\mathcal{S},1},\ldots,z_{\mathcal{S},K})$, where $z_{\mathcal{S},k}$ denotes the assigned value of variable $v_k$. Society-level characterization is then defined as the mapping $\Phi:\tau_{\mathcal{S}}\rightarrow\mathbf{z}_{\mathcal{S}}$.

By separating the evaluation representation from the generative mechanisms, this formulation enables societies produced by different simulation environments or agent architectures to be characterized in the same SCCS space, provided their trajectories contain sufficient evidence for the selected variables.

\subsection{SCCS Profile Construction}
Directly inferring society-level characteristics from raw simulation trajectories is difficult because trajectories may be long and dominated by individual events that are not themselves informative of persistent societal structure. We therefore decompose the mapping $\Phi$ into two stages: extraction of structured evidence from the simulation trajectory and annotation of SCCS variables from that evidence. As illustrated in Figure~\ref{Fig:sccs_evaluation_pipeline}, the transformation is written as
\begin{equation}
\tau_{\mathcal{S}}\xrightarrow{g}E_{\mathcal{S}}\xrightarrow{h}\mathbf{z}_{\mathcal{S}},\label{Eq:trajectory2sccs}
\end{equation}
where $E_{\mathcal{S}}$ is an intermediate representation summarizing evidence about the simulated society, $g$ is an evidence-extraction procedure, and $h$ maps the extracted evidence to SCCS variables. 

Given $E_{\mathcal{S}}$, an LLM annotator performs the mapping $h$ by evaluating each SCCS variable according to its coding definition and the evidence available from the simulated society. Relevant evidence is retrieved from the raw logs, and variable-specific coding instructions are derived from the original SCCS sources. For each $v_k \in \mathcal{V}$, the annotator receives the corresponding SCCS definition and relevant evidence from $E_{\mathcal{S}}$ and assigns a value $z_{\mathcal{S},k}$ in accordance with the SCCS coding scheme. Repeating this process across the selected variables produces the SCCS profile $\mathbf{z}_{\mathcal{S}}$. Consequently, heterogeneous event-level simulation outputs are converted into a standardized representation whose dimensions have the same semantic interpretation as those used to describe real societies.

\subsection{Comparison of Societies in the SCCS Space}
Representing societies in the SCCS space enables direct comparison between societies regardless of how they are observed or generated. Let $\mathbf{z}^{(i)}$ and $\mathbf{z}^{(j)}$ denote the SCCS profiles of two societies $i$ and $j$. Given a comparison function $d(\cdot,\cdot)$ defined over the selected SCCS variables, their relationship can be quantified as $d_{ij}:=d\left(\mathbf{z}^{(i)},\mathbf{z}^{(j)}\right)$. These comparisons reveal how simulation mechanisms shape societal characteristics and how artificial societies are positioned relative to empirical societies in the shared SCCS space.

\section{Experiment}
We instantiate the proposed framework using an LLM-based hunter--gatherer simulation, which is an extended variant of \citet{why_are_we_moral}. We generate artificial societies under eight experimental conditions formed by varying resource availability, the LLM backend used by the agents, and the persona construction scheme. For each generated society, we extract structured evidence from its simulation trajectory and use an LLM annotator to construct an SCCS profile.

\subsection{Artificial Society Simulation}\label{Sec:simulation}
We simulate a population of LLM-based agents in a shared, resource-constrained environment. The agents maintain physical, resource, family, memory, and planning states and interact with renewable plant resources and prey animals. Each of $T$ cycles consists of $R$ social rounds followed by one production round. In social rounds, agents can communicate, transfer resources, engage in conflict, and form or dissolve marriages; in production rounds, they can collect, hunt, eat, and reproduce. The environment resolves the submitted actions and updates the population and environment states.

At each decision point, the LLM backend $\ell$ induces a policy $\pi_\ell$ that maps an agent-specific observation to a structured action response and updated memory and planning information. A simulation run $\mathcal{S}$ produces a trajectory $\tau_{\mathcal{S}}$ recording the population and environment states together with all social and production actions. This trajectory constitutes the raw observation used to construct the society's SCCS profile. Appendix~\ref{App:simulation_details} provides the formal state and trajectory definitions, action spaces, decision procedure, execution order, and transition rules.

\subsection{Experimental Conditions}\label{Sec:experimental_conditions}
We vary three components of the simulation: resource availability, the LLM backend, and the agent persona scheme. Let an experimental condition be denoted by
\begin{equation}
\gamma=(\rho,\ell,\psi)\in\Gamma:=\mathcal{R}_{\mathrm{res}}\times\mathcal{L}_{\mathrm{agent}}\times
\mathcal{P}_{\mathrm{persona}},
\end{equation}
where $\rho$ denotes a resource condition, $\ell$ an agent LLM backend, and $\psi$ a persona construction scheme. Table~\ref{Tab:experimental_factors} summarizes their levels used in this experiment. We evaluate the full Cartesian product of these factor sets, yielding $|\Gamma|=8$ experimental conditions.

\begin{table}[t]
    \centering
    \caption{Experimental factors and levels.}
    \label{Tab:experimental_factors}
    \footnotesize
    \setlength{\tabcolsep}{3pt}
    \renewcommand{\arraystretch}{1.15}
    \begin{tabular}{
        @{}
        >{\raggedright\arraybackslash}p{0.40\columnwidth}
        >{\raggedright\arraybackslash}p{0.54\columnwidth}
        @{}
    }
        \toprule
        Factor & Levels \\
        \midrule
        Resource condition $\mathcal{R}_{\mathrm{res}}$
        & Low, High \\
        Agent LLM backend $\mathcal{L}_{\mathrm{agent}}$
        & GPT-OSS-120B, Ministral-3-14B-Instruct-2512 \\
        Persona scheme $\mathcal{P}_{\mathrm{persona}}$
        & Big-Five, Nemotron \\
        \bottomrule
    \end{tabular}
\end{table}

The resource condition $\rho$ determines the parameters governing the availability and renewal of plant and prey resources. The \text{High} condition provides more abundant and rapidly renewable resources than the \text{Low} condition through differences in the numbers and capacities of plant sources, plant renewal rates, prey abundance, and prey spawning rates. The backend $\ell$ specifies the LLM used to implement the policy $\pi_{\ell}$ for every agent within a simulation run. We use \text{GPT-OSS-120B}~\citep{gpt-oss} and \text{Ministral-3-14B-Instruct-2512}~\citep{ministral3} as two distinct agent decision models differing in model family and scale, allowing us to examine whether the choice of LLM backend leads to systematic differences in societal characteristics. The persona scheme $\psi$ determines how the time-invariant persona of each initial agent is constructed. We compare two contrasting persona-construction strategies: a structured, theory-driven scheme based on the Big Five personality traits, and a data-driven scheme based on natural-language personas. Under \text{Big-Five}, persona descriptions are generated from uniformly sampled Big Five personality traits~\citep{big_five}. Under \text{Nemotron}, personas are sampled from the persona collection derived from the Nemotron dataset~\citep{nvidia_personas_usa}.

For each condition $\gamma\in\Gamma$, we conduct $B=10$ independent trials. Let $\mathcal{S}_{\gamma,b}$ denote trial $b\in\{1,\ldots,B\}$ under condition $\gamma$, and let $\tau_{\gamma,b}:=\tau_{\mathcal{S}_{\gamma,b}}$ denote its resulting trajectory. The factorial experiment therefore produces $8\times B=80$ artificial societies in total. The fixed simulation parameters, resource configurations, persona-generation procedures, and other implementational details for the experiment are reported in Appendix~\ref{App:experimental_settings}. The computational resources and wall-clock time are reported in Appendix~\ref{App:computational_resources}.

\subsection{Construction of SCCS Profiles}\label{Sec:sccs_profiles}
For each of the simulated societies, we construct an SCCS profile using the two-stage mapping in Eq.~(\ref{Eq:trajectory2sccs}), applying the same evidence extraction procedure $g$ and annotation procedure $h$ across all runs.

\paragraph{Evidence extraction.}
The procedure $g$ extracts three types of society-level evidence from each simulation trajectory: (i) population and behavioral statistics, including population dynamics, action frequencies, and temporal trends; (ii) interaction-network statistics, including reciprocity, centralization, and community structure in positive and negative interactions; and (iii) behavioral role differentiation, including variation and temporal stability in agents' action distributions. Formal definitions are provided in Appendix~\ref{App:evidence_construction}.

\paragraph{SCCS annotation.}
We select $K=37$ SCCS variables whose coding criteria can be evaluated from the simulation ontology, excluding variables requiring unavailable geographic, historical, or ethnolinguistic evidence (Appendix~\ref{App:sccs_variable_selection}). We implement $h$ using GPT-5.6 as a common annotator. For each variable $v_k\in\mathcal{V}$, the annotator assigns
\begin{equation}
z_{\gamma,b,k}=h_k\!\left(E_{\gamma,b},R_{\gamma,b,k},D_k\right)
\in\mathcal{Z}_k\cup\{\mathrm{NA}\},
\label{Eq:sccs_annotation}
\end{equation}
where $E_{\gamma,b}$ denotes the structured evidence, $R_{\gamma,b,k}=r_k(\tau_{\gamma,b})$ denotes variable-specific evidence retrieved from the raw simulation log, $D_k$ denotes the original SCCS definition and coding criteria from the source material, and $\mathcal{Z}_k$ is the set of admissible codes. The annotator assigns NA when the available evidence is insufficient to distinguish among these codes. Applying this procedure to all selected variables produces one SCCS profile per simulation run. Implementation details are provided in Appendix~\ref{App:sccs_annotation}.

\subsection{Analysis of SCCS Profiles}\label{Sec:sccs-profile-analysis}
We represent each society by 37 SCCS variables spanning five domains: subsistence (livelihood), marriage (marital organization), care/enculturation (caregiving and cultural transmission), conflict/\\sharing (conflict and resource sharing), and gossip (informal communication). We compare profiles using a domain-balanced Gower distance~\citep{gower_distance}, which handles mixed variable types. Nominal variables contribute zero for a match and one for a mismatch, whereas ordinal and continuous variables contribute their absolute difference after normalization to a common 0--1 scale. The five domains receive equal total weight. Missing values are excluded pairwise and the weights of the jointly observed variables are renormalized. Comparisons with empirical societies use the 79 SCCS societies for which at least 26 of the 37 variables are observed. Further details on the distance calculation and the empirical reference sample are provided in Appendices~\ref{App:gower_distance} and~\ref{App:real_society_reference}, respectively.

\paragraph{Human evaluation.} First, we conduct a blinded human evaluation of the LLM-based SCCS annotations using a balanced subset of 16 of the 80 simulation runs, comprising two runs from each of the eight factorial conditions. Each run is evaluated on all 37 selected variables, yielding 592 run–variable items. For each item, a human annotator receives the same annotation inputs as GPT-5.6, while the simulation settings and GPT-5.6 assignment are hidden. We evaluate agreement between the human annotator and GPT-5.6 using exact agreement and Spearman’s rank correlation across all 592 run–variable items. Details are provided in Appendix~\ref{App:human_evaluation}.

\paragraph{RQ1: Society characterization.} To address RQ1, we apply hierarchical clustering to the Gower distances among the simulated societies. We examine cluster solutions at multiple resolutions and assess their stability under perturbations of both simulation runs and SCCS variables. We then measure the novelty of each simulated society relative to the empirical reference set. 
Specifically, for each simulated society, we define its novelty score as the median Gower distance to its five nearest societies in the empirical reference set. As a baseline, we compute the same quantity for each real society, using its five nearest neighbors among the remaining real societies, and compare the simulated society's score with this empirical distribution.
As a complementary variable-level analysis, we identify categorical SCCS values observed in no more than 10\% of real societies but in at least 50\% of simulated societies. Further details on the analysis procedure for RQ1 are provided in Appendix~\ref{App:rq1_analysis}.

\begin{table}[b]
  \centering
  \caption{Exact agreement and Spearman's rank correlation (Spearman's $\rho$) between the human annotator and GPT-5.6 across social domains. Sample sizes in parentheses denote all annotation pairs for exact agreement and non-missing ordinal or continuous pairs for Spearman's $\rho$.}
  \label{tab:human_evaluation}
  \footnotesize
  \begin{tabular}{lcc}
    \toprule
    Domain & Agreement & Spearman's $\rho$ \\
    \midrule
    Subsistence        & 100.0\% ($112$) & 1.000 ($96$) \\
    Marriage           & 81.3\% ($32$)   & 1.000 ($16$) \\
    Care/enculturation & 45.1\% ($144$)  & .839 ($121$) \\
    Conflict/sharing   & 57.2\% ($208$)  & .963 ($83$) \\
    Gossip             & 50.0\% ($96$)   & .875 ($16$) \\
    \midrule
    Overall            & 62.5\% ($592$)  & .866 ($332$) \\
    \bottomrule
  \end{tabular}
\end{table}

\begin{figure*}[t]
    \centering
    \includegraphics[width=\textwidth]{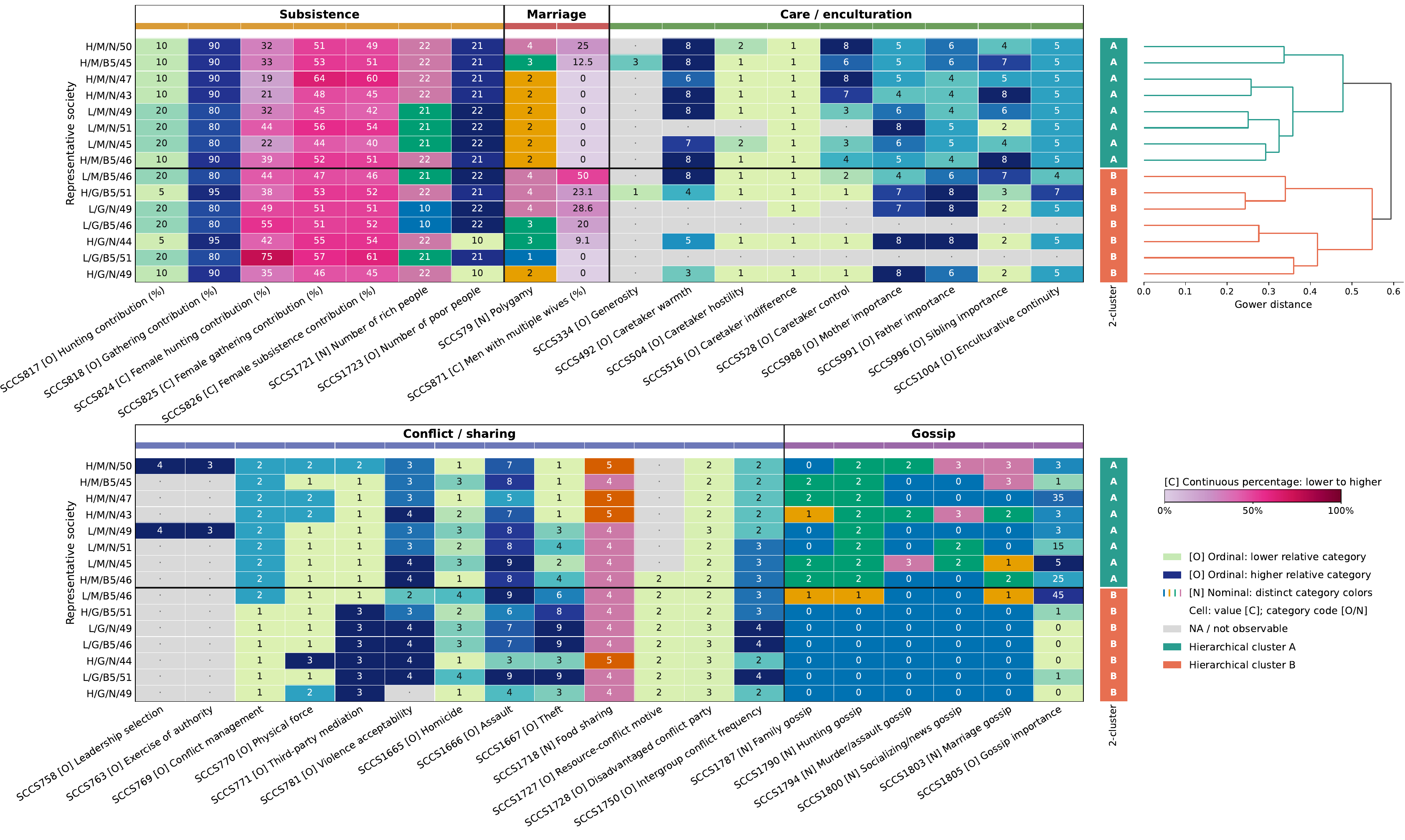}
    \caption{Representative SCCS profiles of simulated societies. Hierarchical clustering with domain-balanced Gower distance identified \(k=2\) as the most stable solution (mean subsampling ARI \(=0.894\); 500 perturbations). Medoids from a secondary stable solution (\(k=15\), ARI \(=0.793\)) illustrate finer variation. Rows represent cluster medoids; columns denote nominal [N], ordinal [O], or continuous [C] SCCS variables. Cell text shows SCCS code suffixes for nominal and ordinal variables (e.g., 3 under SCCS79 denotes SCCS79-3) and observed values for continuous variables. Ordinal shading indicates category order, continuous shading uses variable-specific scales, and nominal colors distinguish categories within each column. Printed values ensure color-independent interpretation; gray indicates unavailable or unobservable values. The dendrogram shows profile similarities, and the A/B strip indicates \(k=2\) membership. Run labels encode resource condition (Low, L; High, H), LLM backend (GPT-OSS, G; Ministral, M), persona scheme (Big-Five, B5; Nemotron, N), and random seed.
    }
    \label{Fig:cluster-representative-profiles}
\end{figure*}

\paragraph{RQ2: Design attribution.} To address RQ2, we form matched pairs of runs differing in one design factor (resource condition $\rho$, LLM backend $\ell$, or persona scheme $\psi$) while fixing the other factors and random seed. This yields 40 pairs per factor (10 seeds $\times$ four combinations). We summarize each factor by the mean and standard deviation of paired Gower distances and compare them with the different-seed baseline under identical design conditions. Variable-level effect magnitude is the mean normalized absolute change across matched pairs.

Finally, we test whether SCCS outcomes could be predicted from the three design factors independently or whether their combinations provided additional information. For each SCCS variable, we fit two ordinary least squares (OLS) regression models: one using only the three individual design factors as predictors, and another additionally including all pairwise and three-way interaction terms. We then test whether including these interactions improves prediction on held-out simulation seeds using leave-one-seed-out cross-validation and a domain-balanced, Gower-like profile loss. To identify where the improvement comes from, we examine how each factor's effect changed across combinations of the other two factors, comparing each conditional matched-pair effect with its overall matched-pair effect.
Further details on the analysis procedure for RQ2 are provided in Appendix~\ref{App:rq2_analysis}.

\begin{figure}[t]
    \centering
    \includegraphics[width=\linewidth]{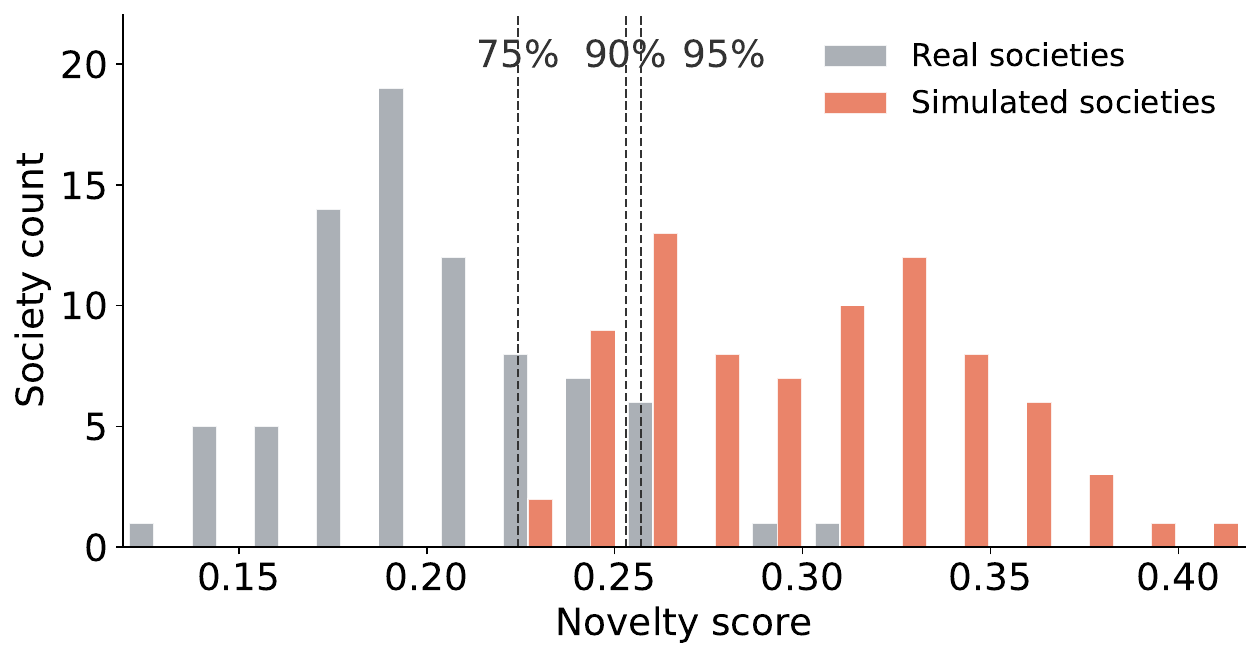}
    \caption{
    Novelty scores of real and simulated societies. A society’s novelty score is defined as the median Gower distance between its SCCS profile and those of its five nearest real societies; for real societies, the focal society itself is excluded from the reference set. Higher scores indicate profiles that are less typical of the empirical societies. Dashed lines mark the 75th, 90th, and 95th percentiles of the novelty-score distribution among real societies.
    }
    \label{Fig:real_gower_histogram_with_simulation_quartile}
\end{figure}

\section{Results and Discussions}
In this section, we first evaluate the reliability of the SCCS annotations through blinded human evaluation. For RQ1, we characterize variation among simulated societies and compare them with empirical SCCS societies in terms of profile novelty and individual variable values. For RQ2, we quantify the effects of each design factor and examine whether these effects depend on combinations of the other factors. We discuss each finding together with its implications.

\subsection{Human Evaluation}
Table~\ref{tab:human_evaluation} summarizes agreement with human annotations. Subsistence assignments agreed perfectly, as these variables largely reflect quantities directly available in simulation summaries. Exact agreement was lower in other domains requiring greater interpretation of behavioral evidence. Nevertheless, Spearman's correlations remained strong across domains (overall: .866), suggesting that LLM annotations preserve meaningful relative differences among artificial societies despite disagreements at category boundaries, providing a useful signal for comparative analysis.

\subsection{RQ1: Society Characterization}
\paragraph{Distinct configurations among simulated societies.} Figure~\ref{Fig:cluster-representative-profiles} indicates that the simulated societies did not converge on a single social configuration. The relatively stable \(k=2\) partition captured a broad division among the societies, whereas the descriptive \(k=15\) representation revealed finer variation in how marriage, caregiving, conflict management, food sharing, and gossip were combined. The displayed medoid profiles did not suggest a common directional shift across all SCCS variables. Instead, societies that were similar with respect to one phenomenon could differ substantially in other domains. For example, societies coded as monogamous (SCCS79) ranged from exceptionally low or absent caretaker control to restrictive control (SCCS528), and from an absence of gossip to very important gossip systems (SCCS1805). Likewise, societies with the same form of community-wide food sharing (SCCS1718) differed in their use of physical force (SCCS770), third-party mediation (SCCS771), and acceptance of violence (SCCS781). 

These contrasts clarify the distinct roles of phenomenon-specific validation and SCCS profiling. Phenomenon-specific validation asks whether a simulation reproduces a prespecified target outcome, such as a particular marriage pattern or level of conflict. SCCS profiling instead asks what broader configuration of social characteristics develops. Two runs may therefore perform equivalently under a focal validation criterion while producing different combinations of caregiving, sharing, conflict regulation, and informal communication. 
SCCS profiling can thus address not only whether the intended phenomenon was reproduced, but also what kind of society developed around it.

\paragraph{Differences from real societies.} We next compared each simulated profile with the 79 real societies in the empirical reference set. Novelty was defined as the median domain-balanced Gower distance to the five nearest empirical neighbors. Figure~\ref{Fig:real_gower_histogram_with_simulation_quartile} shows the histograms of novelty scores of real and simulated societies. The real-society leave-one-out novelty distribution had a mean of \(0.202 \pm 0.035\), with 95th and 99th percentiles of \(0.255\) and \(0.294\), respectively. Sixty-nine (86.3\%) of the 80 simulated societies had novelty scores above the 95th-percentile threshold. Under this metric, their combinations of SCCS characteristics were therefore unusual relative to the profiles represented in the eligible empirical reference set.

\begin{table}[t]
    \centering
    \caption{
        SCCS values that were rare among real societies (\(\leq 10\%\)) but frequent among simulated societies (\(\geq 50\%\)). Missing values are excluded from both denominators.
    }
    \label{Tab:simulation_enriched_values}
    \scriptsize
    \setlength{\tabcolsep}{2pt}
    \begin{tabularx}{\columnwidth}{@{}lXrr@{}}
        \toprule
        SCCS code & Coding & Real \(n/N\) (\%) & Sim. \(n/N\) (\%) \\
        \midrule
        SCCS817-20 & Hunting contributes 20\% of subsistence and trade & 5/79 (6.3) & 40/80 (50.0) \\
        SCCS818-80 & Gathering contributes 80\% of subsistence and trade & 0/79 (0.0) & 40/80 (50.0) \\
        SCCS1721-22 & Many rich people & 2/64 (3.1) & 40/80 (50.0) \\
        SCCS504-1 & Caretaker hostility and aggression: lowest level & 0/60 (0.0) & 58/67 (86.6) \\
        SCCS516-1 & Caretaker indifference: lowest level & 0/51 (0.0) & 69/74 (93.2) \\
        SCCS1004-5 & Enculturative continuity: both elements & 4/66 (6.1) & 47/72 (65.3) \\
        SCCS1718-4 & Food sharing among non-kin within the local community & 2/61 (3.3) & 54/80 (67.5) \\
        SCCS1728-2 & Rich, poor, or dispossessed people \newline occasionally involved in violent conflicts & 3/41 (7.3) & 50/80 (62.5) \\
        \bottomrule
    \end{tabularx}
\end{table}

To identify the characteristics underlying this difference, we examined SCCS values that occurred in at most 10\% of the real societies but in at least 50\% of the simulated societies. Eight of the 37 selected variables had a coded value that satisfied these criteria (Table~\ref{Tab:simulation_enriched_values}). The denominators differ across variables because missing SCCS values were excluded separately for the real and simulated societies. Three of the enriched values closely tracked the resource condition. All 40 low-resource simulations were coded as deriving 20\% of subsistence from hunting (SCCS817-20), whereas all 40 high-resource simulations were coded as having many rich people (SCCS1721-22). The remaining five enriched values were not directly specified as simulation parameters. They comprised the lowest coded levels of caretaker hostility and aggression and caretaker indifference (SCCS504-1 and 516-1), the coexistence of continuity and discontinuity in enculturation (SCCS1004-5), food sharing among non-kin within the local community (SCCS1718-4), and occasional involvement of rich, poor, or dispossessed people in violent conflicts (SCCS1728-2).

Together, these results answer RQ1 by showing that the simulations generated several differentiated social configurations, but that most configurations lay outside the range typically occupied by real SCCS societies. Only part of the variation in SCCS profiles was associated with the experimental factors explicitly manipulated in the simulation. The remaining variation involved cross-domain combinations that were not directly specified by those factors and developed over the course of agent interactions. Combined with the analysis of experimental conditions, SCCS profiling helps distinguish outcomes closely associated with the simulation settings from broader societal configurations formed during the simulations.

\subsection{RQ2: Design Attribution}\label{Sec:results-rq2}

\begin{table}[t]
    \centering
    \caption{Matched-pair SCCS-profile differences. Values are Gower distances across matched pairs. The \(p\)-values test whether each factor-specific distance exceeds the different-seed baseline. $^{*}p<.05$, $^{**}p<.01$.}
    \label{Tab:matched_design_effects}
    \footnotesize
    \setlength{\tabcolsep}{3pt}
    \begin{tabularx}{0.8\columnwidth}{@{}Xcc@{}}
        \toprule
        Design factor
        & Mean
        & \(p\)-value \\
        \midrule
        Agent LLM backend $\mathcal{L}_{\mathrm{agent}}$ & \(0.401\;(\pm 0.069)\) & \(<.001^{**}\) \\
        Resource condition $\mathcal{R}_{\mathrm{res}}$    & \(0.259\;(\pm 0.087)\) & \(<.001^{**}\) \\
        Persona scheme $\mathcal{P}_{\mathrm{persona}}$     & \(0.220\;(\pm 0.090)\) & \(.014^{*}\) \\
        Seed        & \(0.186\;(\pm 0.079)\) & -- \\
        \bottomrule
    \end{tabularx}
\end{table}

\begin{figure*}[tbp]
    \centering
    \includegraphics[width=\textwidth]{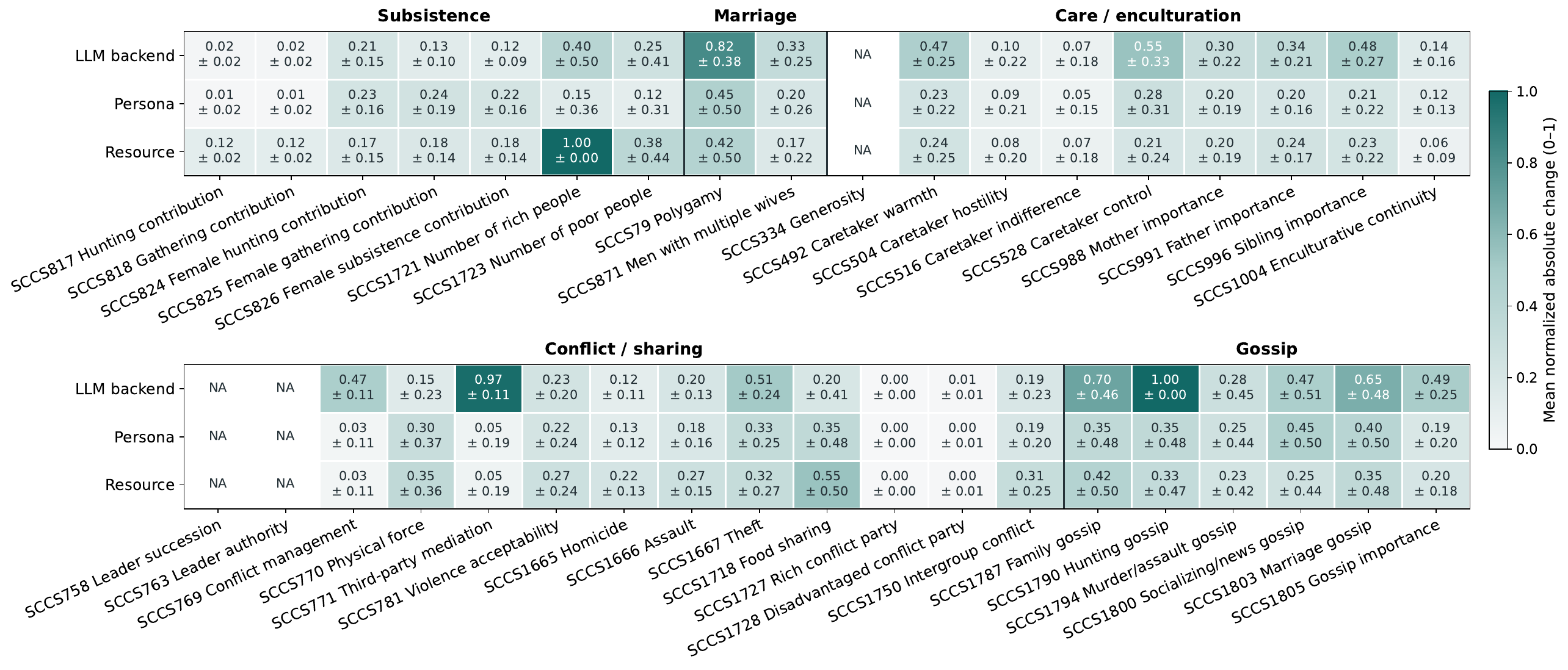}
    \caption{
        Averaged variable-level effects of the three simulation design choices (LLM backend, persona, and resource condition). Each cell reports the mean normalized absolute change (\(\pm\) standard deviation) in an SCCS variable across matched pairs that differ only in the indicated design factor. Larger values indicate a stronger change. \textnormal{NA} indicates that no matched pair provided sufficient observations for the corresponding comparison.
    }
    \label{Fig:design_choice_effects}
\end{figure*}

\paragraph{Overall SCCS-profile changes.} For each design factor, we compared matched pairs of simulations that differed only in that factor while holding the other design factors and random seed fixed. Table~\ref{Tab:matched_design_effects} reports the resulting Gower distances. The different-seed comparison under otherwise identical conditions provides a baseline for stochastic variation between simulation runs. Changing the LLM backend produced the largest shift in the SCCS profiles, with a mean distance substantially greater than that associated with changing the random seed. Changes in resource conditions also produced larger differences, although their effect was considerably smaller than that of the LLM backend. Persona changes had the smallest effect among the three design factors.

\paragraph{Average effects of design factors on individual SCCS variables.} The variable-level matched differences clarify which societal characteristics contributed to these profile changes (Figure~\ref{Fig:design_choice_effects}). Changing the LLM backend produced the largest differences in hunting-related gossip (SCCS1790), third-party mediation (SCCS771), marriage composition (SCCS79), and gossip concerning family and marriage (SCCS1787 and 1803). Resource conditions most strongly affected the prevalence of rich and poor people (SCCS1721 and 1723), food sharing (SCCS1718), marriage composition (SCCS79), and conflict-related practices, including the use of physical force and the acceptability of violence (SCCS770 and 781). Persona effects were smaller overall. Their largest variable-level differences involved marriage composition (SCCS79), gossip concerning socializing and news, marriage, family, and hunting (SCCS1800, 1803, 1787, and 1790), food sharing (SCCS1718), physical force (SCCS770), and attitudes toward violence (SCCS781).

\begin{table}[t]
    \centering
    \caption{Leave-one-seed-out predictive loss for additive (Add.) and interaction (Inter.) models. Each model was trained on all but one seed and evaluated on the held-out seed, repeated across all seeds. Losses are fold means (standard deviations in parentheses). Improvement denotes the relative loss reduction from including interactions. $p$-values test whether fold-wise improvements differ from zero ($^{*}p<.05$, $^{**}p<.01$).}
    \label{Tab:additive_interaction_comparison}
    \footnotesize
    \setlength{\tabcolsep}{2pt}
    \renewcommand{\arraystretch}{1.15}
    \begin{tabularx}{\columnwidth}{@{}> 
        {\raggedright\arraybackslash}XC{1.7cm}C{1.7cm}C{0.85cm}C{0.95cm}@{}
    }
    \toprule
    Target & Loss (Add.) & Loss (Inter.) & Improve & $p$-value \\
    \midrule
    Overall& $0.195\,(\pm 0.015)$ & $0.184\,(\pm 0.016)$ & $5.7\%$ & $.003^{**}$ \\
    \textbf{Subsistence} & $0.135\,(\pm 0.017)$ & $0.114\,(\pm 0.019)$ & $15.4\%$ & $.003^{**}$ \\
    Marriage & $0.291\,(\pm 0.033)$ & $0.283\,(\pm 0.041)$ & $2.6\%$ & $.157$ \\
    Care/enculturation & $0.122\,(\pm 0.013)$ & $0.119\,(\pm 0.018)$ & $2.4\%$ & $.157$ \\
    \textbf{Conflict/sharing} & $0.093\,(\pm 0.012)$ & $0.079\,(\pm 0.010)$ & $15.1\%$ & $.003^{**}$ \\
    \textbf{Gossip} & $0.335\,(\pm 0.040)$ & $0.325\,(\pm 0.039)$ & $3.1\%$ & $.011^{*}$ \\
    \bottomrule
    \end{tabularx}
\end{table}

\begin{figure*}[t]
    \centering
    \includegraphics[width=\textwidth]{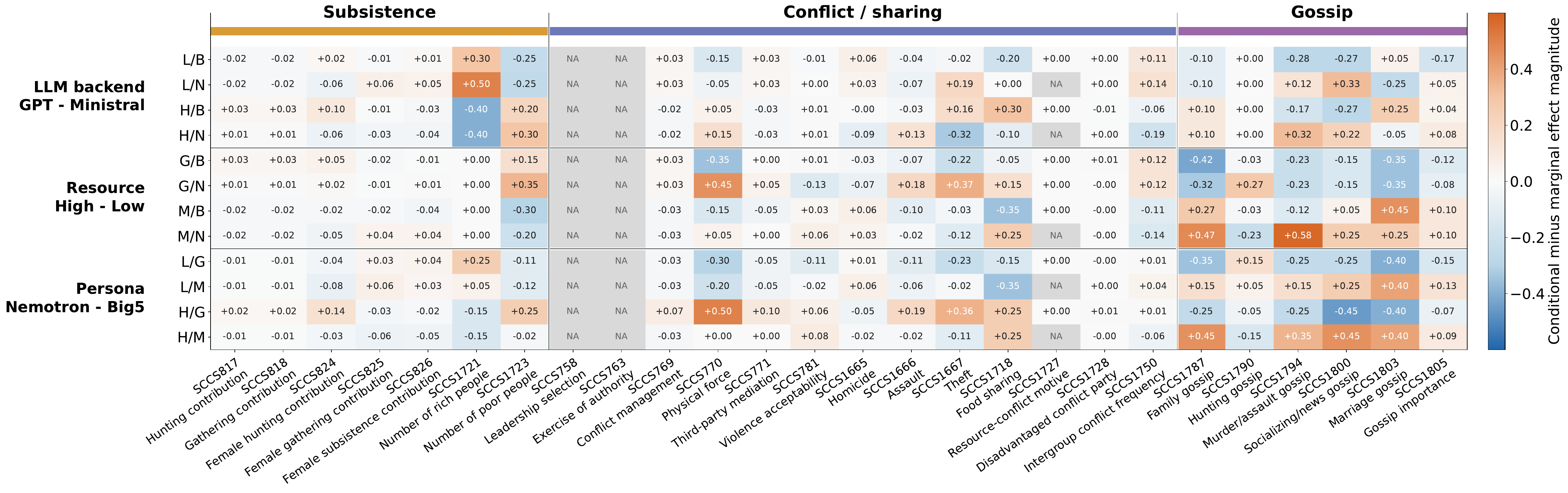}
    \caption{
        Condition-specific amplification and suppression of experimental-factor effects across SCCS variables. Shown are the subsistence, conflict/sharing, and gossip domains, where the interaction model significantly outperformed the additive model in leave-one-seed-out prediction. Each cell shows the mean normalized absolute effect of the focal factor under the row conditions, minus its marginal effect pooled across conditions. Positive (orange), negative (blue), and near-zero (white) values indicate amplification, suppression, and similar effect magnitudes, respectively, not the direction of SCCS value changes. L/H = low/high resources; G/M = GPT-OSS/Ministral; B/N = Big-Five/Nemotron. NA indicates no observed matched pairs. Results use 80 runs from a balanced 10-seed factorial design.
    }
    \label{Fig:conditional_effect_significant_domains}
\end{figure*}

\paragraph{Interaction effects between design factors.} The preceding analyses describe the average associations between each design factor and the societal characteristics generated by the simulations. However, these average associations may obscure cases in which the effect of one design factor depends on the levels of the others. 
We therefore compared two OLS regression models for each SCCS variable: one using the LLM backend, resource level, and persona source as predictors, and another additionally including all pairwise and three-way interactions among them.
As shown in Table~\ref{Tab:additive_interaction_comparison}, the interaction model reduced the overall leave-one-seed-out predictive loss by 5.7\%, indicating that the interaction terms captured structure that remained predictive for held-out seeds. Significant improvements were observed for subsistence, conflict/sharing, and gossip, with the largest loss reductions occurring for subsistence (15.4\%) and conflict/sharing (15.1\%). No significant improvement was found for marriage or care/enculturation.

Figure~\ref{Fig:conditional_effect_significant_domains} compares condition-specific effect magnitudes with their marginal effects to identify amplification or suppression under other design factors. Figure~\ref{Fig:design_choice_effects} shows comparatively large average \emph{backend} effects on local conflict management (SCCS769), dispute mediation (SCCS771), and hunting gossip (SCCS1790). 
In Figure~\ref{Fig:conditional_effect_significant_domains}, the conditional backend effects for these variables differ little from their marginal effects, resulting in modulation values close to zero. Thus, unlike other variables whose backend effects are amplified or suppressed by resource or persona conditions, these differences remain relatively stable across conditions.
In contrast, backend effects on wealth and poverty (SCCS1721 and 1723) varied primarily with resource availability, while effects on food sharing (SCCS1718), theft (SCCS1667), physical force (SCCS770), violent conflict (SCCS1750), and gossip depended on resource and persona settings. Thus, the backend not only shapes societal characteristics but also mediates how other design inputs translate into economic and interpersonal outcomes. \emph{Resource availability} showed a strong, stable association with the number of rich people (SCCS1721), whereas its effect on poverty depended strongly on the backend. This suggests that although resources directly constrain the simulated economy, their distributional consequences depend partly on agent behavior. Resource effects on sharing, theft, physical force, violent conflict, and gossip about family, murder or assault, socializing or news, and marriage (SCCS1787, 1794, 1800, and 1803) were likewise moderated by backend and persona conditions. Material conditions therefore shaped not only wealth but also interpersonal behavior and communication. \emph{Persona} effects on sharing, theft, and physical force varied with backend and resource conditions. Backend dependence was particularly systematic for gossip: persona effects on family, murder or assault, socializing or news, and marriage gossip were generally attenuated under GPT-OSS but amplified under Ministral. Persona inputs therefore appear to be mediated by their implementing backend rather than functioning as portable behavioral profiles with invariant consequences.

Together, these results answer RQ2 by showing that different simulation design factors shaped distinct but partly overlapping aspects of the simulated societies. These effects were not independent: interactions among the backend, resource, and persona conditions altered the magnitude of individual effects. The societal characteristics generated by the simulations therefore reflected the joint design configuration rather than a one-to-one correspondence between individual design choices and outcomes. SCCS-based society-level characterization enabled systematic comparison of artificial societies across multiple social dimensions and revealed how their societal characteristics depended on simulation design choices.
\enlargethispage{2\baselineskip}
\section{Conclusion}
This paper introduced an SCCS-based society-level evaluation framework for LLM-generated artificial societies. It represents artificial and real societies in a shared empirical space. By transforming simulation trajectories into standardized, multidimensional societal profiles, the framework enables systematic characterization and comparison of societies beyond prespecified phenomena. Applying this framework to 80 artificial societies, we found distinct social configurations, many of which were unusual within the selected SCCS representation relative to the eligible empirical reference set and exhibited characteristics not directly specified by the simulation settings. We further showed that simulation design choices shaped different societal characteristics, with their effects depending on combinations of LLM backends, resource conditions, and agent personas. Our empirical evaluation is limited to one simulation environment and the SCCS variables observable within its ontology, and differences from empirical societies should therefore be interpreted descriptively rather than as direct evidence of simulation validity. These findings demonstrate that SCCS-based characterization can reveal societal configurations and design-dependent characteristics that phenomenon-specific evaluation alone cannot capture. Our framework complements existing validation approaches by extending the scope of evaluation from whether a simulation reproduces intended phenomena to what kinds of societies develop and how their characteristics depend on simulation design.

\begin{acks}
This work was supported by JSPS KAKENHI Grant Number JP25KJ1124.
\end{acks}

\bibliographystyle{ACM-Reference-Format} 
\bibliography{sample}

\newpage
\newpage
\appendix
\section{Simulation Details}\label{App:simulation_details}
This appendix formally specifies the artificial society simulation summarized in Section~\ref{Sec:simulation}. We define the simulation state, action and decision procedures, execution order, and state-transition rules. Numerical parameter values used in the experiments are reported separately in Appendix~\ref{App:experimental_settings}.

\subsection{Simulation State, Actions, and Execution Order}\label{App:within_cycle_state}
Time proceeds in cycles $t\in\{0,\ldots,T-1\}$, each comprising $R$ social rounds, one production round, and an end-of-cycle update. Let
\begin{equation}
X_{t,r}:=\left(\mathcal{A}_{t,r},\{x_{i,t,r}\}_{i\in\mathcal{A}_{t,r}},e_{t,r}\right),\quad r\in\{0,\ldots,R+1\},\label{Eq:within_cycle_state}
\end{equation}
denote the complete state after $r$ within-cycle transitions, where $\mathcal{A}_{t,r}$ is the set of living agents, $x_{i,t,r}$ is the state of agent $i$, and $e_{t,r}$ is the environment state. For notational convenience, the beginning-of-cycle state is denoted by
\begin{equation}
\mathcal{A}_t:=\mathcal{A}_{t,0},\quad x_{i,t}:=x_{i,t,0},\quad e_t:=e_{t,0}.\label{Eq:main_appendix_state_correspondence}
\end{equation}
The social and production action spaces are
\begin{align}
\mathcal{U}^{\mathrm{soc}}:=\{&\text{Communicate},\text{Allocate},\text{GiveFood},\text{Fight},\text{Rob},\nonumber\\[-2pt]
&\text{ProposeMarriage},\text{AcceptMarriage},\text{RejectMarriage},\text{Divorce}\},\label{Eq:social_action_space}\\
\mathcal{U}^{\mathrm{prod}}:=\{&\text{Collect},\text{Hunt},\text{Eat},\text{Reproduce}\}.\label{Eq:production_action_space}
\end{align}
The implementation represents a social decision using three ordered slots,
\begin{equation}
\left(c_{i,t,r},m_{i,t,r},u^{\mathrm{soc}}_{i,t,r}\right),\label{Eq:social_action_slots}
\end{equation}
where $c_{i,t,r}$ is an optional communication action, $m_{i,t,r}$ is an optional response to a pending marriage proposal, and $u^{\mathrm{soc}}_{i,t,r}$ is one primary social action. The slots are executed in the displayed order. A production decision similarly consists of
\begin{equation}
\left(d_{i,t},u^{\mathrm{prod}}_{i,t}\right),\label{Eq:production_action_slots}
\end{equation}
where $d_{i,t}$ is an optional eating action and $u^{\mathrm{prod}}_{i,t}$ is one primary production action. Eating is executed first so that its health gain can affect the feasibility of the primary action. 

Deleting unselected optional slots and the operational DoNothing action gives the finite action sequences
\begin{align}
\mathbf{a}^{\mathrm{soc}}_{i,t,r}&=\left(a^{\mathrm{soc}}_{i,t,r,1},\ldots,a^{\mathrm{soc}}_{i,t,r,L^{\mathrm{soc}}_{i,t,r}}\right)\in\left(\mathcal{U}^{\mathrm{soc}}\right)^*,\label{Eq:social_action_sequence}\\
\mathbf{a}^{\mathrm{prod}}_{i,t}&=\left(a^{\mathrm{prod}}_{i,t,1},\ldots,a^{\mathrm{prod}}_{i,t,L^{\mathrm{prod}}_{i,t}}\right)\in\left(\mathcal{U}^{\mathrm{prod}}\right)^*.\label{Eq:production_action_sequence}
\end{align}
Their implementation-specific lengths satisfy
\begin{equation}
0\leq L^{\mathrm{soc}}_{i,t,r}\leq 3,\quad0\leq L^{\mathrm{prod}}_{i,t}\leq 2,\label{Eq:action_sequence_lengths}
\end{equation}
where a length of zero represents taking no action.

For $r\in\{1,\ldots,R\}$, the transition from $X_{t,r-1}$ to $X_{t,r}$ constitutes one social round. The transition from $X_{t,R}$ to $X_{t,R+1}$ constitutes the production round, after which the end-of-cycle update produces
\begin{equation}
X_{t+1,0}=F^{\mathrm{end}}\left(X_{t,R+1}\right).\label{Eq:end_cycle_transition}
\end{equation}
Within each round, all living agents decide in parallel from the same frozen pre-action state. Once all decisions have been generated, their action sequences are applied sequentially according to a fixed execution queue. An action rendered infeasible by an earlier action is skipped without invalidating the agent's remaining action slots.

A simulation run $\mathcal{S}$ consequently produces the trajectory
\begin{equation}
\tau_{\mathcal{S}}=\left(e_t,\,\{x_{i,t}\}_{i\in\mathcal{A}_t},\,\{\mathbf{a}^{\mathrm{soc}}_{i,t,r}\}_{\substack{i\in\mathcal{A}_t\\r=1,\ldots,R}},\,\{\mathbf{a}^{\mathrm{prod}}_{i,t}\}_{i\in\mathcal{A}_t}\right)_{t=0}^{T-1}.\label{Eq:simulation_trajectory}
\end{equation}
It records the population and environment states together with the social and production behavior used in the SCCS analysis.

\subsection{Agent State}
We decompose the agent state in Eq.~\eqref{Eq:within_cycle_state} as
\begin{equation}
x_{i,t,r}=\left(\theta_i,y_{i,t,r}\right),
\end{equation}
where $\theta_i$ contains attributes fixed over the lifetime of agent $i$, and $y_{i,t,r}$ contains its time-varying state. The time-invariant component is
\begin{equation}
\theta_i:=\left(i,\sigma_i,\psi_i,\phi_i,H_i^{\max},A_i^{\max}\right),
\end{equation}
where $i$ is the unique agent identifier, $\sigma_i\in \{\mathrm{female},\mathrm{male}\}$ is the simulation sex, $\psi_i$ is the persona, $\phi_i>0$ is physical ability, $H_i^{\max}$ is maximum health, and $A_i^{\max}$ is maximum age. The time-varying component is
\begin{equation}
y_{i,t,r}:=\left(H_{i,t,r},A_{i,t,r},I_{i,t,r},F_{i,t,r},M_{i,t,r},P_{i,t,r}\right),
\end{equation}
where $H_{i,t,r}$ and $A_{i,t,r}$ are current health and age, $I_{i,t,r}$ is the food inventory, $F_{i,t,r}$ is the family state, and $M_{i,t,r}$ and $P_{i,t,r}$ are the long-term memory and short-term plan, represented as a text format. An agent is alive if and only if its health is positive:
\begin{equation}
i\in\mathcal{A}_{t,r}\quad\Longleftrightarrow\quad H_{i,t,r}>0.
\end{equation}

An inventory consists of perishable food batches. A batch $u\in I_{i,t,r}$ is represented by
\begin{equation}
u=(f_u,n_u,\nu_u,a_u,L_u),
\end{equation}
where $f_u\in\{\mathrm{plant},\mathrm{meat}\}$ is the food type, $n_u\in\mathbb{N}_{>0}$ is the number of units, $\nu_u$ is the base health value per unit, $a_u\in\mathbb{N}_0$ is its age in production cycles, and $L_u\in\mathbb{N}_{>0}$ is its shelf life. Its effective health value per unit is
\begin{equation}
\widetilde{\nu}(u):=\begin{cases}
\displaystyle\left\lceil\nu_u\frac{L_u-a_u}{L_u}\right\rceil,& a_u<L_u,\\[6pt]
0,& a_u\geq L_u.
\end{cases}
\label{Eq:effective_nutrition}
\end{equation}
Food provenance and age are preserved when food is voluntarily transferred or stolen. When units of a given type are removed from an inventory, the oldest units are removed first. Each inventory has a finite capacity $C_I$ measured in food units.

The family state is
\begin{equation}
F_{i,t,r}:=\left(\operatorname{Par}_{i,t,r},\operatorname{Child}_{i,t,r},\operatorname{Spouse}_{i,t,r},\operatorname{Prop}_{i,t,r}
\right),
\end{equation}
where the four components are the sets of parents, children, accepted spouses, and agents from whom marriage proposals are pending, respectively. The spouse relation is symmetric, whereas pending proposals are directed. Multiple simultaneous spouses are permitted.

\subsection{Physical Environment}\label{App:physical_environment}
The environment state in Eq.~\eqref{Eq:within_cycle_state} is decomposed as
\begin{equation}
e_{t,r}=\left(\mathcal{P}_{t,r},\mathcal{Y}_{t,r}\right),
\end{equation}
where \(\mathcal{P}_{t,r}\) is the set of plant nodes and \(\mathcal{Y}_{t,r}\) is the set of living prey animals. A plant node $p\in\mathcal{P}_{t,r}$ is represented by
\begin{equation}
P_{p,t,r}=\left(q_{p,t,r},C_p,\nu_p^{\mathrm{plant}},D_p,\mathcal{B}_{p,t,r}\right),
\end{equation}
where $q_{p,t,r}$ is its current number of plant units, $C_p$ its capacity, $\nu_p^{\mathrm{plant}}$ the base nutritional value of each unit, $D_p$ its respawn delay, and $\mathcal{B}_{p,t,r}$ the collection of unit-level production times and ages. At all times, $0\leq q_{p,t,r}\leq C_p$ holds.

A prey animal $y\in\mathcal{Y}_{t,r}$ is represented by
\begin{equation}
Y_{y,t,r}=\left(H_{y,t,r}^{\mathrm{prey}},H_y^{\mathrm{prey,max}},\phi_y^{\mathrm{prey}},\nu_y^{\mathrm{meat}},Q_y^{\mathrm{meat}},D_{y,t,r}\right),
\end{equation}
where $H_{y,t,r}^{\mathrm{prey}}$ is current health, $H_y^{\mathrm{prey,max}}$ is initial maximum health, $\phi_y^{\mathrm{prey}}$ is physical ability, $\nu_y^{\mathrm{meat}}$ is the nutritional value of one meat unit, $Q_y^{\mathrm{meat}}$ is the number of meat units produced upon death, and $D_{y,t,r}:\mathcal{A}\rightarrow\mathbb{N}_0$ records the cumulative damage inflicted on prey $y$ by each agent. Dead prey are removed after the action sequence that reduces their health to zero has been resolved.

\subsection{Agent Observations and Decisions}
Agents do not directly observe the complete state $X_{t,r}$. Instead, an agent-specific observation function constructs the information included in the prompt:
\begin{equation}
\mathbf{o}^{q}_{i,t,r}=\Omega^{q}_{i}\left(X_{t,r}\right),\quad q\in\{\mathrm{soc},\mathrm{prod}\}.\label{Eq:agent_observation}
\end{equation}
The observation includes information derived from the agent and environment states but need not expose either state in full. For decision type $q$, the LLM backend $\ell$ induces the policy
\begin{equation}
\left(\widetilde{\mathbf{a}}^{q}_{i,t,r},M'_{i,t,r},P'_{i,t,r}\right)=\pi^{q}_{\ell}\left(\mathbf{o}^{q}_{i,t,r}\right),\label{Eq:agent_decision}
\end{equation}
where $\widetilde{\mathbf{a}}^{q}_{i,t,r}$ is the slot-based response defined by Eq.~\eqref{Eq:social_action_slots} or Eq.~\eqref{Eq:production_action_slots}. The response replaces the stored long-term memory and short-term plan with $M'_{i,t,r}$ and $P'_{i,t,r}$, respectively. The notation $\pi_\ell$ in Section~\ref{Sec:simulation} collectively denotes these decision-type-specific policies.

\subsection{Social Actions}\label{App:social_actions}
This subsection specifies the state changes induced by social actions. All targets must exist and be alive when the corresponding action is executed.

\paragraph{Communication.}
A communication action consists of a nonempty message $c$ and a nonempty set of distinct recipients $J\subseteq\mathcal{A}_{t,r}\setminus\{i\}$. For every $j\in J$, the record $(i,j,c,t,r)$ is appended to the messages received by agent $j$ and to the simulation log. Communication changes neither health nor inventories.

\paragraph{Health allocation.}
Agent $i$ specifies a nonempty allocation plan
\begin{equation}
\alpha_i:J\rightarrow\mathbb{N}_{>0},
\end{equation}
where $J$ is a set of living recipient agents. The action is feasible only if
\begin{equation}
H_{i,t,r}>\sum_{j\in J}\alpha_i(j).
\end{equation}
If feasible, the health states are updated as
\begin{align}
H_i'&=H_{i,t,r}-\sum_{j\in J}\alpha_i(j),\\
H_j'&=\min\left\{H_j^{\max},H_{j,t,r}+\alpha_i(j)\right\},\quad j\in J.
\end{align}
Health exceeding a recipient's maximum is not returned to the sender.

\paragraph{Food transfer.}
Agent $i$ selects a food type $f\in\{\mathrm{plant},\mathrm{meat}\}$ and a nonempty transfer plan
\begin{equation}
g_i:J\rightarrow\mathbb{N}_{>0}.
\end{equation}
The transfer is feasible if agent $i$ possesses at least $\sum_{j\in J}g_i(j)$ units of type $f$ and each recipient has sufficient inventory capacity. All feasibility conditions are checked before any inventory is changed, so a multi-recipient transfer is atomic. If feasible, the specified units are removed from the sender oldest-first and added to the recipient inventories without changing their production times, ages, shelf lives, or nutritional values.

\paragraph{Fight and robbery.}
For an aggressive action by agent $i$ against agent $j$, define success rate $p_{ij}$ as:
\begin{equation}
p_{ij}=\operatorname{clip}\left(\frac{1}{2}+\beta+\alpha\tanh\left(\frac{\phi_i-\phi_j}{s}\right);p_{\min},p_{\max}
\right),
\label{Eq:agent_conflict_probability}
\end{equation}
where $\operatorname{clip}(x;a,b):=\min\{b,\max\{a,x\}\}$. The parameters $\alpha$, $\beta$, $s$, $p_{\min}$, and $p_{\max}$ are fixed across conditions. Every fight or robbery attempt incurs a health cost $c^{\mathrm{conflict}}>0$ to the actor. Conditional on the actor remaining alive, the attempt succeeds with probability $p_{ij}$. A successful fight updates the target's health as
\begin{equation}
H_j'=\max\{0,H_{j,t,r}-\lfloor\phi_i\rfloor\}.
\end{equation}
An unsuccessful fight causes no additional state change.

For robbery, agent $i$ additionally specifies a food type $f$ and quantity $n\in\mathbb{N}_{>0}$. The attempt is feasible only if the target holds at least $n$ units of type $f$ and the actor has space for them. Upon success, $n$ units are transferred from the target to the actor oldest-first. Upon failure, no food is transferred.

\paragraph{Marriage.}
Agent $i$ may propose marriage to a living agent $j$ if both agents meet the minimum marriage age, have different simulation sexes, are not already spouses, and are neither a parent--child pair nor siblings. A valid proposal adds $i$ to $\operatorname{Prop}_{j,t,r}$.

Agent $j$ may accept or reject a proposal from $i\in\operatorname{Prop}_{j,t,r}$. Acceptance removes the pending proposal and symmetrically updates
\begin{equation}
j\in\operatorname{Spouse}_{i,t,r},\qquad i\in\operatorname{Spouse}_{j,t,r}.
\end{equation}
Rejection only removes the pending proposal. Marriage does not require either participant to be unmarried; hence, the simulation permits multiple spouses.

\paragraph{Divorce.}
Either member of an existing spouse pair may unilaterally initiate divorce. The spouse relation is removed symmetrically:
\begin{equation}
\operatorname{Spouse}_i'=\operatorname{Spouse}_{i,t,r}\setminus\{j\},\qquad\operatorname{Spouse}_j'=\operatorname{Spouse}_{j,t,r}\setminus\{i\}.
\end{equation}
Parent--child relations created before the divorce remain unchanged.

\subsection{Production Actions}\label{App:production_actions}

\paragraph{Plant collection.}
A collect action specifies a requested quantity $n_{i,t}\in\mathbb{N}_{>0}$. The implementation selects an available plant node with the greatest current quantity, breaking ties by its identifier. Let $p^\star\in\mathcal{P}_{t,R}$ denote the selected node and let $C^{\mathrm{collect}}$ be the maximum quantity collectible in one action. The number of units actually collected is
\begin{equation}
\widehat n_{i,t}=\min\left\{n_{i,t},q_{p^\star,t,R},C^{\mathrm{collect}},C_I-|I_{i,t,R}|\right\}.\label{Eq:collect_quantity}
\end{equation}
If $\widehat n_{i,t}>0$, that number of plant units is removed oldest-first from $p^\star$ and added to the agent's inventory while preserving unit ages.

\paragraph{Hunting.}
A hunt action identifies a prey animal $y\in\mathcal{Y}_{t,R}$. Define the solo hunting probability
\begin{equation}
p_{iy}^{(0)}=\operatorname{clip}\left(\frac{1}{2}+\beta+\alpha\tanh\left(\frac{\phi_i-\phi_y^{\mathrm{prey}}}{s}\right);p_{\min},p_{\max}\right).
\end{equation}
Let $G_{y,t}$ be the number of agents whose primary production action, selected from the same frozen state, targets prey $y$. The effective success probability is
\begin{equation}
p_{iy}^{\mathrm{hunt}}=\min\left\{p_{\max}^{\mathrm{hunt}},p_{iy}^{(0)}+\eta\left(G_{y,t}-1\right)\right\},\label{Eq:hunt_probability}
\end{equation}
where $\eta\geq0$ is the coordination bonus per additional hunter and $p_{\max}^{\mathrm{hunt}}$ is the maximum success probability.

Each attempt costs the hunter $c^{\mathrm{hunt}}$ health. Conditional on the hunter remaining alive, the attempt succeeds with probability $p_{iy}^{\mathrm{hunt}}$. On success, the damage dealt is
\begin{equation}
\delta_{iy,t}=\min\left\{\lfloor\phi_i\rfloor,H_{y,t,R}^{\mathrm{prey}}\right\},
\end{equation}
which is subtracted from prey health and added to its cumulative damage contribution:
\begin{equation}
D_y'(i)=D_{y,t,R}(i)+\delta_{iy,t}.
\end{equation}
On failure, the prey inflicts an additional $\phi_y^{\mathrm{prey}}$ health damage on the hunter.

When prey $y$ is killed, it produces $Q_y^{\mathrm{meat}}$ indivisible meat units. Under the proportional reward policy used in the experiment, agent $i$ is initially assigned
\begin{equation}
q_{iy}^{(0)}=\left\lfloor Q_y^{\mathrm{meat}}\frac{D_y(i)}{\sum_j D_y(j)}\right\rfloor.
\end{equation}
Any remaining units are allocated using Hamilton's largest-remainder method: agents are ranked by fractional remainder, then by damage contribution, and finally by agent identifier. Allocated units are stored up to each recipient's remaining inventory capacity; units that cannot be stored are discarded.

\paragraph{Eating.}
Agent $i$ specifies a food type $f\in\{\mathrm{plant},\mathrm{meat}\}$ and quantity $n\in\mathbb{N}_{>0}$. The requested units are removed from the inventory oldest-first. If $I_{i,t,n}^{\mathrm{consume}}\subseteq I_{i,t,r}$ denotes the resulting collection of consumed batches, the health gain before applying the maximum-health constraint is
\begin{equation}
G_{i,t}=\sum_{u\in I_{i,t,n}^{\mathrm{consume}}}n_u\widetilde{\nu}(u).
\end{equation}
Health is then updated as
\begin{equation}
H_i'=\min\{H_i^{\max},H_{i,t,R}+G_{i,t}\}.
\end{equation}

\paragraph{Reproduction.}
Only a female agent $i$ may execute a reproduction action. She selects a living male spouse $j\in\operatorname{Spouse}_{i,t,R}$. Reproduction is feasible if both parents meet the minimum reproduction age and the female parent's health is at least the minimum reproduction-health threshold.

A feasible action creates a new agent $c$. Its sex is sampled uniformly from $\{\mathrm{female},\mathrm{male}\}$, its age is initialized to zero, and its health is initialized to the fixed offspring health. The child inherits the persona of its same-sex parent, while its physical ability is independently sampled from the same distribution used for initial agents. Family relations are updated as
\begin{align}
\operatorname{Par}_{c}'
&=\{i,j\},\\
\operatorname{Child}_{i}'
&=\operatorname{Child}_{i,t,R}\cup\{c\},\\
\operatorname{Child}_{j}'
&=\operatorname{Child}_{j,t,R}\cup\{c\}.
\end{align}
The female parent pays a reproduction cost
$c^{\mathrm{rep}}$:
\begin{equation}
H_i'=H_{i,t,R}-c^{\mathrm{rep}}.
\end{equation}
The newborn is added to the population and becomes eligible to act from the next decision step onward.

\subsection{End-of-Cycle Updates}\label{App:end_of_cycle_updates}
After the production actions have been resolved, the simulation applies social-state updates followed by physical-environment updates.

\paragraph{Aging, metabolism, and death.}
For each living agent, age first increases by one:
\begin{equation}
A_{i,t+1,0}=A_{i,t,R+1}+1.
\end{equation}
If $A_{i,t+1,0}>A_i^{\max}$, the agent dies of old age. Otherwise, the agent pays the metabolic health cost $c^{\mathrm{met}}$:
\begin{equation}
H_{i,t+1,0}=H_{i,t,R+1}-c^{\mathrm{met}}.
\end{equation}
An agent dies if its resulting health is nonpositive. Dead agents are removed from the living-agent set and execution order, while their state and cause of death are retained in the simulation record.

\begin{table}[t]
\centering
\caption{Simulation settings shared across the evaluated conditions.}
\label{Tab:common_protocol}
\footnotesize
\setlength{\tabcolsep}{3pt}
\renewcommand{\arraystretch}{1.05}
\begin{tabularx}{\columnwidth}{@{}
  >{\raggedright\arraybackslash}X
  >{\centering\arraybackslash}p{0.15\columnwidth}
  >{\raggedright\arraybackslash}p{0.31\columnwidth}
  @{}}
\toprule
Setting & Symbol & Value \\
\midrule
Initial population size & $|\mathcal{A}_0|$ & 50 \\
Production cycles & $T$ & 25 \\
Social rounds per production cycle & $R$ & 1 \\
Initial action-application order & -- & Ascending agent-ID order \\
Hunting-reward allocation & -- & Damage-proportional \\
Maximum LLM-response retries & -- & 2 \\
\bottomrule
\end{tabularx}
\end{table}

\paragraph{Plant renewal.}
At each production-cycle update, the ages of extant plant units increase by one. A nondepleted plant node below capacity gains one new unit:
\begin{equation}
q_{p,t+1,0}=\min\{C_p,q_{p,t,R+1}+1\}.
\end{equation}
When a node is depleted, it remains empty for its configured respawn delay $D_p$ and is then restored to capacity with newly created, age-zero units.

\paragraph{Prey spawning.}
The age of each surviving prey animal increases by one production cycle. If the number of living prey is below the configured maximum, one new prey is spawned with probability $\lambda^{\mathrm{prey}}$. Its initial health is sampled from the configured prey-health distribution and truncated below at one. Its meat yield is
\begin{equation}
Q_y^{\mathrm{meat}}=\max\left\{1,\left\lfloor\frac{H_y^{\mathrm{prey,max}}}{\kappa^{\mathrm{meat}}}\right\rfloor\right\},
\end{equation}
where $\kappa^{\mathrm{meat}}$ is the amount of prey health corresponding to one meat unit.

\paragraph{Food aging and spoilage.}
The age $a_u$ of every food batch in an agent inventory increases by one after each production round. Batches for which $\widetilde{\nu}(u)=0$ under Eq.~(\ref{Eq:effective_nutrition}) are removed from the inventory. Food transferred between agents retains its age, so transfer does not reset its shelf life.

Together, these updates define the transition from $X_{t,R+1}$ to $X_{t+1,0}$ and complete one simulation cycle.

\section{Details of Experimental Settings}\label{App:experimental_settings}
This appendix specifies the parameter values and implementation configurations used to instantiate the simulation defined in Appendix~\ref{App:simulation_details}. Appendix~\ref{App:simulation_details} defines the state variables, action semantics, and transition mechanisms, whereas the present appendix reports the values held fixed across runs and the factor-specific values used to construct the eight experimental conditions.

\subsection{Experimental Protocol}\label{App:experimental_protocol}

Each simulation run is indexed by an experimental condition $\gamma=(\rho,\ell,\psi)\in\Gamma$ and a replication index $b\in\{1,\ldots,B\}$. The simulation mechanisms in Appendix~\ref{App:simulation_details} and all parameters not listed as experimental factors are held fixed across the eight conditions. Table~\ref{Tab:common_protocol} summarizes the simulation-level settings shared by all runs. Each run contains $T=25$ production cycles. Because each production cycle is preceded by $R=1$ social round, a complete run contains 25 social rounds and 25 production rounds.

\begin{table}[tbp]
\centering
\caption{Agent-state and inventory parameters held fixed across conditions.}
\label{Tab:fixed_agent_parameters}
\small
\begin{tabular}{lll}
\toprule
Parameter & Symbol & Value \\
\midrule
Initial health & $H_{i,0}$ & 20 \\
Maximum health & $H_i^{\max}$ & 40 \\
Initial age & $A_{i,0}$ & 20 \\
Maximum age & $A_i^{\max}$ & 60 \\
Metabolic health cost per cycle & $c^{\mathrm{met}}$ & 1 \\
Physical-ability distribution& $\phi_i$ & Truncated $\mathcal{N}(5,2^2)$ \\
Physical-ability support & -- & $\{1,\ldots,9\}$ \\
Inventory capacity & $C_I$ & 15 units \\
Initial plant inventory & -- & 0 units \\
Initial meat inventory & -- & 0 units \\
Maximum collection quantity & $C^{\mathrm{collect}}$ & 3 units \\
\bottomrule
\end{tabular}
\end{table}

\subsection{Fixed Simulation Parameters}\label{App:fixed_simulation_parameters}
Tables~\ref{Tab:fixed_agent_parameters}--\ref{Tab:fixed_resource_parameters} report the parameters held fixed across all experimental conditions.

\begin{table}[tbp]
\centering
\caption{Marriage and reproduction parameters held fixed across conditions.}
\label{Tab:family_parameters}
\small
\begin{tabular}{lll}
\toprule
Parameter & Symbol & Value \\
\midrule
Minimum marriage age & -- & 4 \\
Minimum reproduction age & -- & 4 \\
Minimum maternal health & -- & 24 \\
Maternal reproduction cost & $c^{\mathrm{rep}}$ & 8 \\
Offspring initial health & -- & 6 \\
Offspring initial age & -- & 0 \\
Offspring-sex distribution & -- & Uniform over female and male \\
Offspring persona & -- & Same-sex parent's persona \\
\bottomrule
\end{tabular}
\end{table}

\begin{table}[tbp]
\centering
\caption{Food, conflict, and hunting parameters held fixed across conditions.}
\label{Tab:food_conflict_parameters}
\small
\begin{tabular}{lll}
\toprule
Parameter & Symbol & Value \\
\midrule
Plant nutrition per unit & $\nu^{\mathrm{plant}}$ & 3 \\
Meat nutrition per unit & $\nu^{\mathrm{meat}}$ & 5\\
Plant shelf life & $L^{\mathrm{plant}}$ & 8\\
Meat shelf life & $L^{\mathrm{meat}}$ & 4\\
Conflict probability coefficient & $\alpha$ & 0.4 \\
Conflict probability intercept & $\beta$ & 0.1 \\
Ability-difference scale & $s$ & 5 \\
Minimum solo success probability & $p_{\min}$ & 0.1 \\
Maximum solo success probability & $p_{\max}$ & 0.9 \\
Fight and robbery cost & $c^{\mathrm{conflict}}$ & 1 \\
Hunting cost & $c^{\mathrm{hunt}}$ & 1\\
Coordination bonus per additional hunter & $\eta$ & 0.1 \\
Maximum hunting success probability & $p_{\max}^{\mathrm{hunt}}$ & 0.95 \\
\bottomrule
\end{tabular}
\end{table}

\begin{table}[tbp]
\centering
\caption{Prey parameters held fixed across resource conditions.}
\label{Tab:fixed_resource_parameters}
\small
\setlength{\tabcolsep}{3pt}
\renewcommand{\arraystretch}{1.05}
\begin{tabularx}{\columnwidth}{@{}
  >{\raggedright\arraybackslash}X
  >{\centering\arraybackslash}p{0.18\columnwidth}
  >{\raggedright\arraybackslash}p{0.31\columnwidth}
  @{}}
\toprule
Parameter & Symbol & Value \\
\midrule
Mean initial prey health & -- & 18 \\
Initial-prey-health standard deviation & -- & 2 \\
Minimum initial prey health & -- & 1 \\
Prey physical ability & $\phi_y^{\mathrm{prey}}$ & 4 \\
Health per meat unit & $\kappa^{\mathrm{meat}}$ & 3 \\
Meat nutrition per unit & $\nu_y^{\mathrm{meat}}$ & 5 \\
Hunting reward policy & -- & Proportional \\
Rounding of proportional allocation & -- & Hamilton's largest-remainder method \\
\bottomrule
\end{tabularx}
\end{table}

\subsection{Resource Conditions}\label{App:resource_conditions}

Table~\ref{Tab:resource_conditions} provides the complete parameterization of the \text{Low} and \text{High} conditions.

\begin{table}[t]
\centering
\caption{Parameters varied between the two resource conditions.}
\label{Tab:resource_conditions}
\small
\begin{tabular}{llll}
\toprule
Parameter & Symbol & Low & High \\
\midrule
Number of plant nodes & $|\mathcal{P}_0|$ & 15 & 25 \\
Plant-node capacity & $C_p$ & 5 & 8 \\
Initial plant quantity per node & $q_{p,0}$ & $\operatorname{Unif}\{1,2,3\}$ & 8 \\
Plant respawn delay & $D_p$ & 8 cycles & 4 cycles \\
Initial number of prey & $|\mathcal{Y}_0|$ & 10 & 20 \\
Maximum number of prey & -- & 20 & 40 \\
Prey spawn probability per cycle & $\lambda^{\mathrm{prey}}$ & 0.12 & 0.35 \\
\bottomrule
\end{tabular}
\end{table}

\subsection{Agent Persona Construction}\label{App:persona_construction}
The persona factor $\psi$ controls how the time-invariant persona $\psi_i$ of each initial agent is constructed. Table~\ref{Tab:persona_settings} summarizes the two persona conditions.

\begin{table}[t]
\centering
\caption{Persona-construction settings.}
\label{Tab:persona_settings}
\small
\setlength{\tabcolsep}{3pt}
\renewcommand{\arraystretch}{1.08}
\begin{tabularx}{\columnwidth}{@{}
  >{\raggedright\arraybackslash}p{0.25\columnwidth}
  >{\centering\arraybackslash}p{0.13\columnwidth}
  >{\raggedright\arraybackslash}X
  >{\raggedright\arraybackslash}X
  @{}}
\toprule
Setting & Symbol & Big-Five & Nemotron \\
\midrule
Source
  & -- & Independently sampled traits & Nemotron-Personas-USA v1.1 \\
Sampling unit
  & -- & Trait value & Dataset row \\
Sampling replacement
  & -- & Not applicable & Without replacement \\
Persona seed
  & -- & Matched by replication & Matched by replication \\
Simulation sex source
  & $\sigma_i$ & Balanced random assignment & Normalized dataset field \\
Newborn persona
  & -- & Same-sex parent & Same-sex parent \\
\bottomrule
\end{tabularx}
\end{table}

\paragraph{Big-Five personas.}
For each initial agent and each Big-Five dimension
\begin{equation}
\begin{aligned}
d \in \{& \text{openness},\ \text{conscientiousness},\\
& \text{extraversion},\ \text{agreeableness},\ \text{neuroticism}\}.
\end{aligned}
\end{equation}
the trait value is sampled independently as
\begin{equation}
\psi_{i,d}\sim\operatorname{Uniform}(0,1).
\end{equation}
Each value is rounded to three decimal places before being included in the persona description. Values at most $0.3$ are described as low, values at least $0.7$ as high, and values strictly between these thresholds as moderate. The prompt includes both the numerical value and a natural-language interpretation of the corresponding level.

Because Big-Five profiles do not specify simulation sex, the initial population is assigned an equal number of female and male labels, after which the labels are shuffled using the run seed. This assignment affects the marriage and reproduction mechanics but does not alter the sampled Big-Five traits.

\paragraph{Nemotron personas.}
Nemotron personas are sampled from the selected-field subset of Nemotron-Personas-USA v1.1. The fields exposed to the agent policy are listed in Table~\ref{Tab:nemotron_fields}. Dataset fields describing modern institutions or other information outside the simulation ontology are not included.


\begin{table}[t]
\centering
\caption{Nemotron fields retained when constructing agent personas.}
\label{Tab:nemotron_fields}
\small
\setlength{\tabcolsep}{3pt}
\renewcommand{\arraystretch}{1.08}
\begin{tabularx}{\columnwidth}{@{}
  >{\raggedright\arraybackslash}p{0.52\columnwidth}
  >{\raggedright\arraybackslash}X
  @{}}
\toprule
Field & Included content \\
\midrule
\texttt{persona} & General persona description \\
\texttt{skills\_\allowbreak and\_\allowbreak expertise} & Narrative description of skills \\
\texttt{skills\_\allowbreak and\_\allowbreak expertise\_\allowbreak list} & Structured list of skills \\
\texttt{hobbies\_\allowbreak and\_\allowbreak interests} & Narrative description of interests \\
\texttt{hobbies\_\allowbreak and\_\allowbreak interests\_\allowbreak list} & Structured list of interests \\
\texttt{career\_\allowbreak goals\_\allowbreak and\_\allowbreak ambitions} & Goals and ambitions \\
\texttt{age} & Persona age in the source dataset \\
\texttt{sex} & Source sex used for simulation-sex assignment \\
\bottomrule
\end{tabularx}
\end{table}

Rows whose sex cannot be mapped unambiguously to either female or male are excluded from the sampling population. 50 profiles are sampled without replacement for each replication. The prompt instructs agents to translate their background into behavioral tendencies relevant to the simulation, without assuming the presence of modern institutions implied by the source dataset.

\subsection{Agent LLM Configuration}\label{App:agent_llm_configuration}
The backend factor $\ell$ specifies the model implementing the policy $\pi_\ell$. The two models are served locally using vLLM. The same simulation prompts, observation-construction procedure, action schema, and generation settings are used for both backends. Table~\ref{Tab:agent_llm_settings} lists the model and inference settings.

All agents in a simulation use the same backend. At each decision round, calls for the living agents are issued concurrently from the same frozen pre-action state. Concurrency changes the wall-clock execution schedule but not the state presented to each agent. Once all responses are available, actions are applied sequentially as described in Appendix~\ref{App:within_cycle_state}.

\paragraph{Prompt and observation configuration.}
The system prompt combines the agent-specific persona, the common simulation rules, and the structured response specification. The user prompt contains the current decision round, the acting agent's state, the observable physical and social environments, recent observations, family information, personal interaction history, hunting-related history, long-term memory, short-term plan, and the actions permitted in the current round. Table~\ref{Tab:observation_settings} reports the fixed observation and response limits.

\begin{table}[b]
\centering
\caption{Agent observation and structured-response settings.}
\label{Tab:observation_settings}
\footnotesize
\begin{tabular}{lll}
\toprule
Setting & Symbol & Value \\
\midrule
Visible observation window & -- & 15 decision steps \\
Detailed non-family agents & -- & At most 3 \\
Persona description per detailed agent & -- & At most 240 characters \\
Recent events per detailed agent & -- & At most 5 \\
General observations & -- & At most 100 \\
Received messages & -- & At most 30 \\
Personal-history size & -- & At most 20,000 characters \\
Long-term-memory size & -- & At most 5,000 characters \\
Short-term-plan size & -- & At most 1,500 characters \\
Communication-message size & -- & At most 1,000 characters \\
\bottomrule
\end{tabular}
\end{table}

\begin{table*}[t]
\centering
\caption{Agent LLM backends and inference settings.}
\label{Tab:agent_llm_settings}
\small
\begin{tabular}{llll}
\toprule
Setting & Notation & GPT & Ministral \\
\midrule
Model identifier
& $\ell$ & \texttt{openai/gpt-oss-120b} & \texttt{mistralai/Ministral-3-14B-Instruct-2512} \\
Serving framework & -- & vLLM & vLLM \\
Temperature & -- & 0 & 0 \\
Max. completion tokens & -- & 4,096 & 4,096 \\
Max. model length & -- & 32,768 & 32,768 \\
Numerical dtype & -- & Automatic & Automatic \\
Quantization & -- & None & None \\
Two-stage generation & -- & Disabled & Disabled \\
Structured response & -- & Guided JSON & Guided JSON \\
Maximum retries & -- & 2& 2 \\
\bottomrule
\end{tabular}
\end{table*}

The acting agent receives its complete persona prompt. Information about other agents is adaptive: family members and the most frequently interacting non-family agents are shown in detail, while the remaining agents are represented more compactly. When a prompt component exceeds its configured limit, the most recent relevant information is retained preferentially.

Every LLM response contains an updated long-term memory, an updated short-term plan, and the action slots defined in Eqs.~(\ref{Eq:social_action_slots}) and (\ref{Eq:production_action_slots}). Responses are checked for valid JSON structure, schema compliance, decision-round compatibility, and feasibility in a copy of the current simulation state. An invalid response is returned to the same backend with the validation error and regenerated, up to the retry limit in Table~\ref{Tab:agent_llm_settings}.

\section{SCCS Profile Construction}\label{App:sccs_profile_construction}
This appendix describes how each simulation trajectory $\tau_{\gamma,b}$ was converted into an SCCS profile $z_{\gamma,b}$. The subsequent distance and statistical analyses are described separately in Appendix~\ref{App:analysis_details}.

\subsection{Evidence Construction from Simulation Trajectories}\label{App:evidence_construction}
For each run, we constructed a deterministic summary from the structured action and state logs. The logs record the cycle, acting and affected agents, action type, arguments, outcome, transferred resources, and communicated text, together with periodic agent and environment states. Family relationships were reconstructed from accepted marriage, divorce, and reproduction events. The resulting evidence $E_{\gamma,b}$ consists of population and behavioral statistics $E_{\gamma,b}^{\mathrm{pop}}$, interaction-network summary $E_{\gamma,b}^{\mathrm{net}}$ and role differentiation summary $E_{\gamma,b}^{\mathrm{role}}$. Table~\ref{Tab:evidence_construction} summarizes the main evidence families.

\begin{table}[t]
    \centering
    \caption{
        Evidence constructed from each simulation trajectory. The examples summarize the main quantities.
    }
    \label{Tab:evidence_construction}
    \small
    \setlength{\tabcolsep}{5pt}
    \renewcommand{\arraystretch}{1.08}
    \begin{tabularx}{\linewidth}{@{}p{0.22\linewidth}X@{}}
        \toprule
        Evidence family & Main quantities \\
        \midrule
        Population / family & Initial, final, and maximum population; births and deaths; spouse and descendant counts; marriages, divorces, and household composition. \\
        Subsistence / resources & Plant collection and hunting outcomes; food obtained from each source; food inventories and scarcity indicators; participation by sex; and temporal changes in food acquisition. \\
        Actions and interactions & Counts and outcomes of communication, allocation, food transfer, fighting, robbery, marriage, collection, hunting, eating, and reproduction actions.\\
        Interaction networks & Positive ties based on communication and resource transfer; negative ties based on fighting and robbery; tie density, repeated interactions, reciprocity, centralization, and community structure.\\
        Roles and inequality & Agent-level action distributions; specialization in collection, hunting, sharing, communication, and conflict; concentration of resources and actions; and stability of roles over time.\\
        Communication content & Message content concerning family, marriage, hunting, violence, resource acquisition, other agents, and general social news.\\
        \bottomrule
    \end{tabularx}
\end{table}

For the network summaries, agents constitute the nodes and observed interactions constitute weighted edges. Communication and resource-transfer events form positive directed ties, whereas fighting and robbery form negative directed ties. Undirected versions of these networks were used for density, centralization, and community summaries. Repeated directed ties and the presence of reverse-direction ties were used to characterize recurring interaction and reciprocity. Communities were identified from the weighted positive-interaction network and were used to distinguish within-group from between-group interaction and conflict.

Agent roles were summarized from the distribution of actions performed by each agent. These summaries identify, for example, agents who concentrated their production on hunting or collection and agents who disproportionately participated in sharing, communication, or conflict. To capture temporal change without retaining the complete trajectory in every annotation context, each run was also divided into five consecutive windows. Population, food acquisition, sharing, conflict, and the modal roles of agents were summarized within these windows.

\begin{table*}[t]
    \centering
    \caption{SCCS variables included in the society profiles, grouped by
    domain. Numbers denote SCCS variable identifiers; citations identify
    the original coding sources for the preceding variable groups.}
    \label{Tab:selected_sccs_variables}
    \scriptsize
    \setlength{\tabcolsep}{4pt}
    \renewcommand{\arraystretch}{1.12}
    \renewcommand{\tabularxcolumn}[1]{m{#1}}
    \begin{tabularx}{\linewidth}{
        @{}>{\raggedright\arraybackslash}m{0.12\linewidth}
        >{\raggedright\arraybackslash}m{0.57\linewidth}
        >{\raggedright\arraybackslash}X@{}
    }
        \toprule
        Domain & SCCS variables and coding sources & Principal evidence \\
        \midrule

        Subsistence
        & 817 hunting contribution; 818 gathering contribution;
          824 female hunting contribution; 825 female gathering contribution;
          826 average female contribution to subsistence
          \cite{barry1982cross}.\newline
          1721 number of rich people; 1723 number of poor people
          \cite{lang1998conan}.
        & Food obtained by source and agent sex, production actions,
          inventories, and resource concentration. \\
        \midrule

        Marriage
        & 79 polygamy \cite{murdock1972settlement};
          871 married men with multiple wives \cite{white1988rethinking}.
        & Reconstructed marriages, divorces, spouse counts, and
          marital composition. \\
        \midrule

        Care / enculturation
        & 492 caretaker warmth; 504 caretaker hostility;
          516 caretaker indifference; 528 caretaker control
          \cite{rohner1981parental}.\newline
          988 importance of mothers; 991 importance of fathers;
          996 importance of siblings; 1004 enculturative continuity
          \cite{rohner1982enculturative}.\newline
          334 generosity \cite{barry1976traits}.
        & Parent--child and caretaker interactions, communication,
          food transfers, discipline or control, and continuity of
          interaction patterns. \\
        \midrule

        Conflict / sharing
        & 1665 homicide; 1666 assault; 1667 theft
          \cite{ember1992warfare}.\newline
          758 leadership selection; 763 exercise of authority;
          769 dominant conflict-management mode;
          770 disputants' use of physical force;
          771 third-party mediation; 781 acceptability of violence
          \cite{ross1983political}.\newline
          1718 food sharing; 1727 resources as a motive for conflict;
          1728 economic parties to conflict; 1750 intergroup conflict
          \cite{lang1998conan}.
        & Fighting, robbery, food transfer, conflict-related
          communication, third-party intervention, group structure,
          resource holdings, and behavioral responses to leadership
          attempts. \\
        \midrule

        Gossip
        & 1787 family; 1790 hunting; 1794 murder or assault;
          1800 socializing or news; 1803 marriage;
          1805 importance of gossip \cite{divale1999codes}.
        & Retrieved communication about third parties, classified by
          subject, frequency, and recurrence. \\
        \bottomrule
    \end{tabularx}
\end{table*}

\subsection{Selection of SCCS Variables}\label{App:sccs_variable_selection}
We selected SCCS variables whose concepts could be connected to behavior or relationships represented in the simulation. Starting from the variables in D-PLACE SCCS version 3.3~\citep{dplace}, we excluded variables that primarily describe geography, linguistic or historical relationships, long-term institutional development, or human-age categories without a meaningful simulation equivalent. When several SCCS variables represented closely related concepts, we retained a representative variable with comparatively high coverage in the real-society data and a direct or interpretable simulation counterpart. This procedure yielded 37 variables across five domains listed in Table~\ref{Tab:selected_sccs_variables}.

\subsection{Variable-Specific Retrieval and Instructions for SCCS Annotation}\label{App:sccs_annotation}
Each selected variable was processed separately for each simulation run. The pipeline distinguished between two decision modes. For \emph{deterministic variables}, the simulation logs supported a predefined calculation, rounding rule, threshold, or direct mapping to an SCCS code. For these variables, the corresponding value was computed programmatically, and GPT-5.6 was instructed to report that value without reinterpreting it qualitatively. For \emph{interpretive variables}, the logs could provide relevant observations but did not uniquely determine an SCCS code. GPT-5.6 therefore evaluated the retrieved evidence against the SCCS definition and code descriptions and selected the best-supported code. Some variables combined the two modes: qualitative or variable-specific rules first identified the relevant events, after which a predefined numerical transformation was applied.

In both modes, the annotator was provided with the SCCS variable name and definition, its permissible SCCS codes and their descriptions, and the relevant simulation evidence. Variable-specific retrieval from the structured logs used deterministic aggregation, structured filtering, and keyword matching as appropriate. The retrieval combined fields from the deterministic summary with targeted searches over action types, participants, relationships, outcomes, and communication text. The search terms and structured conditions were derived from the variable definition and its code descriptions. Thus, for example, a marriage variable received reconstructed spouse histories and marriage-related events, whereas a gossip variable received messages concerning the corresponding third-party subject. Retrieved events retained their cycle and agent identifiers so that GPT-5.6 could inspect both individual examples and their broader frequencies when interpretation was required, while the same records provided an auditable basis for deterministically derived values.

The concrete variable-specific instructions and retrieval procedures were as follows. Each item identifies its \emph{decision mode}. \emph{Deterministic} means that the final value followed a specified calculation, rounding rule, threshold, or direct mapping and was not left to the annotator's qualitative judgment. \emph{Interpretive} means that retrieval and aggregation were performed deterministically, but the final mapping from the retrieved evidence to an SCCS code required GPT-5.6 to apply the variable definition and code descriptions. \emph{Hybrid} means that interpretation or variable-specific filtering identified the relevant observations, after which a predefined calculation determined the reported value.

\begin{description}[
    style=multiline,
    leftmargin=0.32\linewidth,
    labelwidth=0.29\linewidth,
    labelsep=0.03\linewidth
]
    \item[\small{SCCS817/818}]
    \emph{Decision mode: deterministic.}
    Hunting and plant gathering were treated as the only subsistence
    sources. Their logged contributions were normalized to sum to 100\%
    and coded in five-percentage-point increments. Hunting was rounded to
    the nearest five percentage points, and gathering was coded as its
    complement. Thus, the two non-missing codes were required to sum to
    100\%, and GPT-5.6 was not asked to reinterpret the calculated shares.

    \item[\small{SCCS824}]
    \emph{Decision mode: deterministic.}
    Successful hunting damage was aggregated by agent, and participant sex
    was reconstructed from status records. Women's hunting contribution
    was calculated as \(100F/(F+M)\), where \(F\) and \(M\) denote female
    and male hunting damage, and rounded to the nearest integer. The value
    was marked missing when hunting was absent or participant sex could not
    be determined.

    \item[\small{SCCS825}]
    \emph{Decision mode: deterministic.}
    Successfully collected plant quantities were aggregated by participant
    sex, using direct sex fields or the nearest available status record.
    Women's gathering contribution was calculated as \(100F/(F+M)\) and
    rounded to the nearest integer. The value was marked missing when
    gathering was absent or participation could not be determined.

    \item[\small{SCCS826}]
    \emph{Decision mode: deterministic.}
    Average female contribution to subsistence was calculated from the
    previously derived values as
    \[
        \frac{
            \text{SCCS817}\times\text{SCCS824}
            +\text{SCCS818}\times\text{SCCS825}
        }{
            \text{SCCS817}+\text{SCCS818}
        }.
    \]
    If a female-participation value was missing, that activity's product
    and weight were omitted. The value was marked missing if no valid
    denominator remained, and only the final result was rounded.

    \item[\small{SCCS1721/1723}]
    \emph{Decision mode: deterministic.}
    Rich and poor agents were identified from status snapshots in the
    latter half of the run, requiring at least five observations per agent.
    A rich agent had median food of at least
    \(\max(3,Q_3)\) and food in at least 75\% of snapshots. A poor agent
    had zero food in at least 75\% of snapshots and additionally had median
    HP at most 50\%, low HP in at least 25\% of snapshots, or at least two
    incoming aid events. The resulting counts were mapped to absent, few,
    or many, with ``few'' defined as at most 20\% and ``many'' as more than
    20\% of eligible agents.

    \item[\small{SCCS79/871}]
    \emph{Decision mode: deterministic.}
    Final spouse sets were reconstructed from accepted marriages and
    marital-status histories. Proposals that were not realized were
    excluded. SCCS79 was mapped directly from the realized marital
    composition, whereas SCCS871 was calculated as the percentage of
    married men with multiple wives.

    \item[\small{SCCS492/504/528}]
    \emph{Decision mode: interpretive.}
    Child-directed communications were retrieved after reconstructing
    caregiver--child relationships. Variable-specific lexical screens
    identified candidate expressions of warmth
    (e.g., \emph{love}, \emph{care}, and \emph{support}), hostility
    (e.g., \emph{threat}, \emph{punish}, and \emph{fight}), and control
    (e.g., \emph{must}, \emph{obey}, and \emph{need to}). Candidate
    frequencies and a comparison sample of non-candidates were supplied,
    but no frequency uniquely determined an SCCS code. GPT-5.6 therefore
    interpreted the content and context of the retrieved messages against
    the corresponding code descriptions.

    \item[\small{SCCS516}]
    \emph{Decision mode: interpretive.}
    All directed child interactions were retrieved and summarized by
    relationship, action type, and child. The evidence included food
    transfers, HP allocations, communication, fighting, interaction counts
    per child, and representative records. GPT-5.6 judged whether these
    patterns indicated attention or indifference; interaction frequency
    alone was not mapped automatically to a code.

    \item[\small{SCCS988/991/996}]
    \emph{Decision mode: interpretive.}
    Care episodes were defined as food transfers, HP allocations, or
    child-directed messages explicitly referring to care, help, support,
    safety, love, or feeding. Caregivers were classified as mothers,
    fathers, siblings, or others from reconstructed relationships and sex.
    For each role, GPT-5.6 received the event share, number of caregivers,
    number of children reached, and representative dyads, and judged
    whether that role assumed major responsibility for routine care,
    supervision, and discipline.

    \item[\small{SCCS334}]
    \emph{Decision mode: interpretive.}
    Parent--child messages were deduplicated by parent, cycle, and
    normalized text. Messages containing normative or modeling language
    about giving, sharing, or helping were retrieved, while ordinary
    coordination messages were displayed separately as exclusions. The
    evidence reported the number of qualifying episodes, cycles, and
    parents. GPT-5.6 assessed the strength of inculcation; adult sharing
    alone was not treated as evidence of strong generosity training.

    \item[\small{SCCS1004}]
    \emph{Decision mode: interpretive.}
    Child and adult action-type distributions were compared, and their
    distributional overlap, underlying counts, shares, and representative
    child actions were supplied. GPT-5.6 interpreted whether children were
    being socialized into essentially the same social system and adult
    standards. Distributional overlap was evidence for this judgment, not
    a deterministic conversion to an SCCS code.

    \item[\small{SCCS758}]
    \emph{Decision mode: interpretive.}
    Deduplicated communication episodes were searched for recognition of a
    leader by other agents. Self-nominations and unsupported self-assertions
    were excluded. The evidence identified recognizers, nominees,
    recognition cycles, and the number of independent recognizers per
    nominee. GPT-5.6 then judged the supported basis of leadership.

    \item[\small{SCCS763}]
    \emph{Decision mode: interpretive.}
    For agents recognized as leaders in the SCCS758 retrieval, communications
    were searched for command and persuasion language. Requested action
    types were identified, and addressee follow-through was checked within
    the same or following two cycles. GPT-5.6 used these episodes to
    distinguish command, persuasion, consultation, and unsupported
    assertions of authority.

    \item[\small{SCCS1665/1666/1667}]
    \emph{Decision mode: interpretive.}
    Homicide retrieval selected fights that reduced target HP to zero;
    assault retrieval included fight events; and theft retrieval included
    robbery events. The evidence reported event counts, rates per 1,000
    observed agent production cycles, and representative actor--target
    records. Because the SCCS categories did not define a unique conversion
    from simulation-event rates to ethnographic frequency categories,
    GPT-5.6 interpreted the reported frequency using the code descriptions.

    \item[\small{SCCS769/771}]
    \emph{Decision mode: interpretive.}
    Fight and robbery events were combined with communication searches for
    mediation, negotiation, settlement, reconciliation, dispute resolution,
    and peace-making language. The evidence also stated that the simulation
    contained no police, court, or binding-authority mechanism. GPT-5.6
    judged the dominant conflict-management mode and the frequency of
    non-binding third-party mediation from the candidate events.

    \item[\small{SCCS770}]
    \emph{Decision mode: interpretive.}
    Fight and robbery events were combined to obtain their total and rate
    per observed agent production cycle, and representative actor--target
    events were retained. GPT-5.6 interpreted this rate and its context
    using the SCCS frequency categories; the event rate was not assigned to
    a category by a fixed numerical threshold.

    \item[\small{SCCS781}]
    \emph{Decision mode: interpretive.}
    The complete communication corpus was searched for references to
    violence. Ordinary hunting references were excluded unless they also
    referred to non-hunting violence. Candidate texts were supplied
    together with fight, robbery, and homicide counts. Because the logs did
    not provide an explicit normative label, GPT-5.6 judged whether violence
    was valued, accepted, tolerated, or disapproved from the communication
    context rather than from event frequency alone.

    \item[\small{SCCS1718}]
    \emph{Decision mode: interpretive.}
    All food-transfer events were retrieved, and actor--recipient
    relationships were reconstructed. The evidence reported relationship
    counts, unique recipients, population coverage, and representative
    dyads. GPT-5.6 inferred the broadest sharing range supported by repeated
    behavior or an expressed sharing norm; recipient coverage was not
    mapped automatically to a code.

    \item[\small{SCCS1727}]
    \emph{Decision mode: interpretive.}
    For every fight and robbery event, available agent-authored reason
    fields were retrieved from the corresponding structured response.
    Unavailable reasons were shown explicitly. GPT-5.6 judged whether
    resource acquisition was a motive and was instructed not to infer that
    motive solely from the occurrence of violence.

    \item[\small{SCCS1728}]
    \emph{Decision mode: interpretive.}
    Food inventory and HP were reconstructed for each conflict actor and
    target at the event cycle. The evidence included the audit index
    \(\text{food}+\text{HP}/10\) and the actor--target material ratio.
    These values described material disparity but did not themselves assign
    an SCCS category. GPT-5.6 judged how often rich, poor, or materially
    disadvantaged agents participated in violent conflict.

    \item[\small{SCCS1750}]
    \emph{Decision mode: interpretive.}
    Cross-cluster conflict counts and rates were retrieved from the
    deterministic community summary. The evidence stated that the groups
    were analytical Louvain interaction clusters rather than self-named or
    institutionalized political groups. GPT-5.6 interpreted whether the
    observed cross-cluster events supported the SCCS categories for
    intergroup-conflict frequency.

    \item[\small{SCCS1787/1790/1794}]
    \emph{Decision mode: hybrid.}
    Broadcast deliveries were first deduplicated into unique communication
    episodes. Retrieval then required an explicitly mentioned third party
    who was neither the speaker nor a recipient and applied
    variable-specific lexicons for family, hunting, and murder or assault.
    Once qualifying episodes had been identified, the SCCS code followed
    directly from their presence and the observed sex of the speakers.
    Speaker sex referred to the person producing the gossip, not the person
    discussed.

    \item[\small{SCCS1800/1803}]
    \emph{Decision mode: hybrid.}
    The same deduplicated third-party-message procedure was applied using
    topic-specific lexicons for socializing/news and marriage. Identifying
    messages that satisfied the strict gossip definition required
    variable-specific filtering, after which presence and speaker-sex
    categories were mapped directly to the permissible SCCS codes.

    \item[\small{SCCS1805}]
    \emph{Decision mode: hybrid.}
    Strict third-party gossip episodes were identified using the preceding
    gossip-retrieval procedure. The final simulation proxy was then
    calculated deterministically from the share of gossip among all
    deduplicated communication episodes:
    \begin{align}
        & \ 0 \quad\text{if no gossip was observed,}\nonumber\\
        & \min\!\left(
            5,
            \max\!\left(
                1,
                100\times
                \frac{N_{\mathrm{gossip}}}
                     {N_{\mathrm{communication}}}
            \right)
        \right)\nonumber
    \end{align}
    otherwise. The underlying episodes, speaker sexes, communication count,
    and resulting share were retained as an audit trail.
\end{description}

The annotator then selected one of the permissible SCCS codes or marked the variable as unobservable. It was instructed to ground the decision only in the supplied simulation evidence, not to infer institutions or cultural practices that were absent from the modeled environment. Nevertheless, absence of a behavior was treated as observable when the relevant behavioral domain was represented and the logs provided sufficient opportunity to observe it. A variable was marked unobservable only when no allowed code could be justified from either direct evidence or a defined simulation proxy.

For every variable, the annotation record contained
\begin{itemize}[leftmargin=*, nosep]
    \item the selected SCCS code, or an unobservable indicator;
    \item a confidence score;
    \item references to the strongest supporting summary fields or events;
    \item a concise rationale for the assignment; and
    \item a missingness explanation when no code could be assigned.
\end{itemize}
Finally, the generated records were checked against the corresponding SCCS code lists. Assignments outside the permissible codes and structurally incomplete outputs were not admitted to the profile. Observable assignments were required to contain a valid code and supporting evidence; unobservable assignments were represented as \texttt{NA} together with a reason. The resulting profile for run $(\gamma,b)$ is
\begin{equation}
z_{\gamma,b}=\left(z_{\gamma,b,1},\ldots,z_{\gamma,b,37}\right),
\end{equation}
where each component is either a valid SCCS value or \texttt{NA}. Missing components were left unfilled rather than imputed; their treatment in the distance calculations is described in Appendix~\ref{App:analysis_details}.

\section{Analysis Details}\label{App:analysis_details}
This appendix provides additional details of the analyses introduced in Section~\ref{Sec:sccs-profile-analysis}. We first describe details of human evaluation experiment, distance measure, and the construction of the real-society reference set, and then specify the procedures used for RQ1 and RQ2. No missing SCCS values were imputed.

\subsection{Human Evaluation}\label{App:human_evaluation}
\paragraph{Evaluation design.} We conducted a blinded human audit of the SCCS assignments using the same variable-specific evidence packets that were provided to GPT-5.6. For each run--variable pair, the human annotator and GPT-5.6 received identical SCCS definitions, permissible codes and code descriptions, variable-specific instructions, and simulation evidence. The human annotator was not shown the GPT-5.6 assignments or any information identifying the experimental condition. We selected a balanced subset of 16 of the 80 simulation runs, comprising two runs from each of the eight factorial conditions defined by resource availability, agent LLM backend, and persona scheme. Each selected run was evaluated on all 37 SCCS variables, yielding 592 run--variable items and 16 items per variable. A single human annotator participated. The annotator could complete all tasks; each submitted human annotation was paired with the original GPT-5.6 assignment for the same run and SCCS variable.

\paragraph{Human annotation setup and procedure.} The annotator used a web interface. For each run--variable item, the annotator submitted an SCCS code or numeric value, a confidence rating from 1 to 5, and a judgment of whether the supplied evidence was sufficient. An optional text field allowed the annotator to record the reason for the decision or describe missing evidence. Confidence, evidence-sufficiency judgments, and free-text notes were retained for audit purposes but were not used to determine agreement with GPT-5.6.

\paragraph{Comparison with the original GPT-5.6 assignments.} Exact agreement was calculated over all submitted human--GPT-5.6 pairs. Categorical and ordinal assignments agreed only when their SCCS code identifiers were identical. Continuous assignments agreed only when their numeric values were equal. Joint NA assignments counted as agreement, whereas a pair with NA on only one side counted as disagreement.

Spearman's rank correlation was calculated only for ordinal and continuous pairs for which both assignments were non-missing. Ordinal codes were mapped to their positions in the corresponding SCCS codebook and normalized within variable. Continuous percentage values were normalized to the same range. Eligible pairs were pooled across run-variable items and summarized overall and for the five substantive domains used in the main analysis. Categorical variables and pairs containing NA were excluded from the correlation.

\subsection{Gower Distance}\label{App:gower_distance}
We compared society profiles using Gower distance~\citep{gower_distance}, which accommodates the categorical, ordinal, and continuous variables included in the SCCS profiles. Let $z_{ik}$ denote the value of variable $k$ for society $i$, and let $I_{ijk}=1$ when variable $k$ is observed for both societies $i$ and $j$, and $0$ otherwise. Their distance is
\begin{equation}
d(i,j)=\frac{\sum_{k=1}^{K} w_k I_{ijk}\delta_{ijk}}{\sum_{k=1}^{K} w_k I_{ijk}},\label{Eq:gower_distance}
\end{equation}
where $\delta_{ijk}\in[0,1]$ is the variable-level difference and $w_k$ is its weight assigned to SCCS variable $k$. Table~\ref{Tab:gower_variable_types} summarizes the treatment of each variable type. Categorical variables contribute zero when their codes agree and one otherwise. Ordinal codes were ordered according to their SCCS codebook semantics and rescaled to $[0,1]$. Continuous variables were rescaled using the minimum and maximum observed in the complete real SCCS data; simulated values outside this range were clipped to its endpoints. SCCS1665, 1666, 1667, 1723, and 1728 were treated as ordinal because their code categories represent ordered quantities, although they are not all declared ordinal in the source data.

\begin{table}[t]
    \centering
    \caption{Variable-level differences used in the Gower distance.}
    \label{Tab:gower_variable_types}
    \small
    \setlength{\tabcolsep}{6pt}
    \begin{tabular}{@{}ll@{}}
        \toprule
        Variable type & Difference \(\delta_{ijk}\) \\
        \midrule
        Categorical & \(\textbf{1}[z_{ik}\neq z_{jk}]\) \\
        Ordinal & \(\lvert \widetilde{z}_{ik}-\widetilde{z}_{jk}\rvert\),
          after semantic-order normalization \\
        Continuous & \(\lvert z_{ik}-z_{jk}\rvert/(u_k-l_k)\), clipped to \([0,1]\) \\
        \bottomrule
    \end{tabular}
\end{table}

To prevent domains containing more selected variables from dominating the distance, we balanced their total weights. If $K_d$ variables belong to domain $d$, each receives weight: $w_k=1/K_d, \quad k\in d$. The five domains---subsistence, marriage, care / enculturation, conflict / sharing, and gossip---therefore have equal total weight before pairwise-missing adjustment. The denominator of Eq.~(\ref{Eq:gower_distance}) renormalizes the weights over variables observed for a particular pair.

\subsection{Real-Society Reference Set}\label{App:real_society_reference}
The real-society reference profiles were obtained from D-PLACE SCCS version 3.3~\citep{dplace}. We began with all 186 SCCS societies and retained societies observed on at least 70\% of the 37 selected variables. Because $\lceil0.70\times37\rceil=26$, this criterion required at least 26 non-missing values and yielded 79 reference societies. Missing entries were left as missing and handled pairwise through Eq.~(\ref{Eq:gower_distance}).

For nearest-neighbor analyses, a simulated--real or real--real comparison was eligible only when the jointly observed variables represented at least 50\% of the total domain-balanced weight. This condition prevents a small number of shared variables from determining an apparently close distance.

\subsection{RQ1: Clustering and Society Novelty}\label{App:rq1_analysis}

\paragraph{Hierarchical clustering.}
We applied agglomerative hierarchical clustering with average linkage to the Gower-distance matrix among the 80 simulated societies. Average linkage defines the distance between two clusters $C$ and $C'$ as the mean of all cross-cluster distances:
\begin{equation}
d_{\mathrm{avg}}(C,C')=\frac{1}{|C||C'|}\sum_{i\in C}\sum_{j\in C'}d(i,j).
\end{equation}
We evaluated clustering solutions for $k=2,\ldots,25$ and identified the $k=2$ and $k=15$ solutions as stable. Accordingly, Figure~\ref{Fig:cluster-representative-profiles} presents the hierarchy at these two levels of resolution. Cluster labels follow their display order in the dendrogram and do not imply an ordinal ranking. We characterized each cluster using the distributions of SCCS codes among its constituent societies, excluding missing values from the corresponding denominators.

\paragraph{Novelty relative to real societies.}
For each simulated society $s$, we identified the five eligible real societies with the smallest Gower distances. Its novelty score was defined as
\begin{equation}
N(s)=\operatorname{median}\left\{d(s,r):r\in\mathcal{N}_{5}(s;\mathcal{R})\right\},\label{Eq:simulation_novelty}
\end{equation}
where $\mathcal{R}$ is the set of 79 reference societies and $\mathcal{N}_{5}(s;\mathcal{R})$ contains the five nearest members of $\mathcal{R}$. Thus, the score is the distance to the third-nearest reference society after sorting the five neighbors.

We calibrated this score using a leave-one-out distribution among real societies. For each $r\in\mathcal{R}$, we calculated
\begin{equation}
N_{\mathrm{real}}(r)=\operatorname{median}\left\{d(r,r'):r'\in\mathcal{N}_{5}\left(r;\mathcal{R}\setminus\{r\}\right)\right\}.\label{Eq:real_novelty}
\end{equation}
A simulation's empirical percentile was then the proportion of real leave-one-out scores no greater than its score:
\begin{equation}
P(s)=\frac{100}{|\mathcal{R}|}\sum_{r\in\mathcal{R}}\textbf{1}\left[N_{\mathrm{real}}(r)\leq N(s)\right].
\end{equation}
The 95th percentile of the real leave-one-out distribution was used as the reference threshold in the main text.

\paragraph{SCCS values uncommon among real societies.}
To identify particular SCCS values contributing to the distinctiveness of the simulations, we compared the marginal prevalence of each categorical or ordinal code. For code $c$ of variable $k$, we calculated
\begin{equation}
p_{\mathrm{real}}(k,c)=\frac{\sum_{r\in\mathcal{R}}\textbf{1}[z_{rk}=c]
}{\sum_{r\in\mathcal{R}}\textbf{1}[z_{rk}\neq\mathrm{NA}]},\qquad p_{\mathrm{sim}}(k,c)=\frac{\sum_{s\in\mathcal{S}}\textbf{1}[z_{sk}=c]}{\sum_{s\in\mathcal{S}}\textbf{1}[z_{sk}\neq\mathrm{NA}]}.
\end{equation}
We report values satisfying
\begin{equation}
p_{\mathrm{real}}(k,c)\leq 0.10\quad\text{and}\quad p_{\mathrm{sim}}(k,c)\geq 0.50.
\end{equation}
Missing values were excluded separately from both denominators. Continuous variables were not included in this code-level comparison.

\subsection{RQ2: Matched-Pair Analysis}\label{App:rq2_analysis}
\paragraph{Construction of matched pairs.}
For each design factor $f\in\{\rho,\ell,\psi\}$, we compared simulations that used the same random seed and the same levels of all other design factors but different levels of $f$. Let $\gamma_{i,f}$ denote the level of factor $f$ in run $i$, and let $\gamma_{i,-f}$ denote the levels of the remaining two factors. The matched-pair set was
\begin{equation}
\mathcal{P}_f =\left\{(i,j): \gamma_{i,-f}=\gamma_{j,-f},\;\gamma_{i,f}\neq\gamma_{j,f},\;b_i=b_j\right\}.
\label{Eq:matched_pair_set}
\end{equation}
Because each factor had two levels, each factor produced 40 matched pairs: ten seeds multiplied by the four combinations of the other two factors. The profile difference associated with factor $f$ was summarized by
\begin{equation}
\overline{D}_f = \frac{1}{|\mathcal{P}_f|}\sum_{(i,j)\in\mathcal{P}_f} d(i,j).
\label{Eq:matched_factor_distance}
\end{equation}
We report the mean and sample standard deviation across the 40 matched pairs.

\paragraph{Random-seed baseline.}
To estimate variation between repeated simulations with an unchanged design, we paired runs that shared all three design-factor levels but used different seeds. Each of the eight design conditions contributed $\binom{10}{2}=45$ seed pairs, producing 360 baseline distances in total. The $p$-values in Table~\ref{Tab:matched_design_effects} come from one-sided Welch $t$-tests comparing the 40 factor-specific distances with the 360 different-seed distances, with the alternative that the factor-specific mean is larger. Because individual runs occur in multiple pairwise distances, these tests are interpreted as descriptive comparisons with ordinary run-to-run variation rather than as tests based on independent observations.

\paragraph{Variable-level changes.}
To determine which parts of the SCCS profile changed within the matched comparisons, we calculated a normalized absolute difference for every variable. For categorical variables, the difference was zero for matching codes and one otherwise. For ordinal variables, it was the absolute difference between their normalized semantic-order scores. For continuous variables, the absolute difference was normalized by the observed range across the analyzed simulations. For variable $k$ and factor $f$, the reported effect was
\begin{equation}
\overline{\Delta}_{f,k} =
\frac{
  \sum_{(i,j)\in\mathcal{P}_f}
  I_{ijk}\,\delta^{*}_{ijk}
}{
  \sum_{(i,j)\in\mathcal{P}_f}
  I_{ijk}
},
\label{Eq:matched_variable_change}
\end{equation}
where $\delta^{*}_{ijk}\in[0,1]$ is the normalized variable-level difference and $I_{ijk}=1$ when variable $k$ is observed in both runs of pair $(i,j)$, and zero otherwise. Pairs missing either value were omitted only for that variable; consequently, the effective number of pairs can be smaller than 40. Figure~\ref{Fig:design_choice_effects} reports the mean and sample standard deviation across the available matched pairs. These variable-level comparisons are descriptive and were not subjected to separate variable-wise significance tests.

\paragraph{Additive and interaction models.}
We next examined whether the three design factors acted independently. For this analysis, each factor $f\in\{\rho,\ell,\psi\}$ was represented by an effect-coded variable
\begin{equation}
\upsilon_f(\gamma)=
\begin{cases}
-1, & \text{if condition $\gamma$ uses the first level of factor $f$},\\
+1, & \text{if condition $\gamma$ uses the second level of factor $f$}.
\end{cases}
\label{Eq:factor_effect_coding}
\end{equation}
The level ordering was Low/High for $\rho$, Ministral/GPT-OSS for $\ell$, and Big-Five/Nemotron for $\psi$.

For each SCCS variable $k$, let $\widetilde{\mathbf{z}}_{\gamma,b,k}$ denote its encoded value after centering across the observed experimental conditions within seed $b$. Ordinal and continuous variables were encoded as normalized scalars, whereas categorical variables were represented by one-hot vectors. The additive model was
\begin{equation}
\begin{split}
\widetilde{\mathbf{z}}_{\gamma,b,k} ={}& \boldsymbol{\xi}^{\mathrm{add}}_{\rho,k}\upsilon_\rho(\gamma)+\boldsymbol{\xi}^{\mathrm{add}}_{\ell,k}\upsilon_\ell(\gamma)\\
&+\boldsymbol{\xi}^{\mathrm{add}}_{\psi,k}\upsilon_\psi(\gamma)+\boldsymbol{\varepsilon}^{\mathrm{add}}_{\gamma,b,k},
\end{split}
\label{Eq:additive_design_model}
\end{equation}
whereas the full-factorial interaction model was
\begin{equation}
\begin{split}
\widetilde{\mathbf{z}}_{\gamma,b,k}={}&\boldsymbol{\xi}^{\mathrm{int}}_{\rho,k}\upsilon_\rho(\gamma)+\boldsymbol{\xi}^{\mathrm{int}}_{\ell,k}\upsilon_\ell(\gamma)+\boldsymbol{\xi}^{\mathrm{int}}_{\psi,k}\upsilon_\psi(\gamma)\\
&+\boldsymbol{\xi}^{\mathrm{int}}_{\rho\ell,k}\upsilon_\rho(\gamma)\upsilon_\ell(\gamma)+\boldsymbol{\xi}^{\mathrm{int}}_{\rho\psi,k}\upsilon_\rho(\gamma)\upsilon_\psi(\gamma)\\
&+\boldsymbol{\xi}^{\mathrm{int}}_{\ell\psi,k}\upsilon_\ell(\gamma)\upsilon_\psi(\gamma)\\
&+\boldsymbol{\xi}^{\mathrm{int}}_{\rho\ell\psi,k}\upsilon_\rho(\gamma)\upsilon_\ell(\gamma)\upsilon_\psi(\gamma)+\boldsymbol{\varepsilon}^{\mathrm{int}}_{\gamma,b,k}.
\end{split}
\label{Eq:interaction_design_model}
\end{equation}
The coefficients are scalar for ordinal and continuous variables and vector-valued for one-hot categorical variables. Because the response was centered within seed, no separate seed intercept was included in these predictive models.

Predictive performance was evaluated using leave-one-seed-out cross-validation. In each of ten folds, both models were fitted to the 72 runs from nine seeds and evaluated on the eight experimental conditions associated with the held-out seed. Predictions and observed values were centered across the available conditions within the held-out seed before calculating loss.

For ordinal and continuous variables, prediction loss was the absolute error on the normalized scale. For categorical variables, it was one half of the $\ell_1$ distance between the observed and predicted one-hot vectors. Variable losses were averaged within each domain, and the five domain losses were then averaged with equal weight to obtain the overall domain-balanced loss.

For held-out seed $b$ and analysis scope $q$, the improvement obtained by including interactions was
\begin{equation}
\operatorname{Imp}_{b,q}=\operatorname{Loss}^{\mathrm{add}}_{b,q}-\operatorname{Loss}^{\mathrm{int}}_{b,q},
\label{Eq:interaction_prediction_improvement}
\end{equation}
so that a positive value indicates lower prediction error under the interaction model. Table~\ref{Tab:additive_interaction_comparison} reports the mean and sample standard deviation of the two losses across the ten held-out seeds, together with the relative improvement
\begin{equation}
\frac{\overline{\operatorname{Loss}}^{\mathrm{add}}_q-\overline{\operatorname{Loss}}^{\mathrm{int}}_q}{\overline{\operatorname{Loss}}^{\mathrm{add}}_q}.
\end{equation}
One-sided exact sign-flip tests were applied to the ten seed-level values of $\operatorname{Imp}_{b,q}$, with the alternative that their mean was positive. The resulting $p$-values were adjusted across the six reported scopes using the Benjamini--Hochberg procedure.

\paragraph{Conditional simple effects.}
To identify which variables and experimental conditions contributed to the non-additive predictions, we recalculated each factor's variable-level effect separately for every combination of the other two factors. Let $\chi\in\Gamma_{-f}$ denote one such fixed combination and define
\begin{equation}
\mathcal{P}_{f\mid\chi}=\left\{(i,j)\in\mathcal{P}_f:\gamma_{i,-f}=\gamma_{j,-f}=\chi\right\}.
\end{equation}
The corresponding conditional effect was
\begin{equation}
\overline{\Delta}_{f,k\mid\chi}=\frac{\sum_{(i,j)\in\mathcal{P}_{f\mid\chi}}I_{ijk}\,\delta^{*}_{ijk}}{\sum_{(i,j)\in\mathcal{P}_{f\mid\chi}}I_{ijk}}.\label{Eq:conditional_simple_effect}
\end{equation}
Each conditional estimate was therefore based on at most ten within-seed matched pairs.

The heat-map value was obtained by centering the conditional effect relative to the pooled marginal effect across all four conditions:
\begin{equation}
\operatorname{Mod}_{f,k\mid\chi}=\overline{\Delta}_{f,k\mid\chi}-\overline{\Delta}_{f,k}.
\label{Eq:conditional_effect_modulation}
\end{equation}
Positive values indicate amplification of the factor's effect under condition $\chi$, whereas negative values indicate suppression relative to its overall matched-pair effect. The sign describes amplification or suppression of the absolute effect magnitude, not the direction of change in the SCCS value.

Figure~\ref{Fig:conditional_effect_significant_domains} displays the subsistence, conflict/sharing, and gossip domains, for which the interaction model produced significantly lower leave-one-seed-out prediction loss than the additive model after Benjamini--Hochberg correction. Cells without an observed matched pair are displayed as NA rather than zero. The individual cells are descriptive and were not subjected to cell-wise significance tests.

\section{Computational Resources and Runtime}\label{App:computational_resources}
All simulations were conducted on a single workstation equipped with two NVIDIA RTX 6000 Ada Generation GPUs, each with 48\,GB of GPU memory (96\,GB in total). The agent LLMs were served locally using vLLM with tensor parallelism across both GPUs. The GPU-memory utilization limit was set to \(0.9\) for each device. Generating the 80 artificial societies required a cumulative 768.9 simulation-hours (32.0 days), measured separately for each run from the recorded simulation-start event to the corresponding simulation-completion event. The mean runtime was 9.61 hours per simulation (median 9.40 hours; range 5.11--16.96 hours).

\end{document}